\documentclass[acmsmall,nonacm]{acmart}

\usepackage{enumitem}
\usepackage{array}
\usepackage{tikz}
\usetikzlibrary{arrows.meta,calc,fit,backgrounds,positioning,decorations.pathreplacing}
\usepackage{subcaption}
\usepackage{fancyvrb}

\definecolor{cblue}{HTML}{1F4E79}
\definecolor{corange}{HTML}{C55A11}
\definecolor{cgreen}{HTML}{3B7D23}
\definecolor{cred}{HTML}{A61C1C}
\definecolor{cgray}{HTML}{7F7F7F}

\tikzset{
  hv/.style={circle, draw=black, fill=white, line width=0.6pt, minimum size=6mm,
    inner sep=0pt, font=\small},
  hvin/.style={hv, draw=cblue, fill=cblue!18},
  hvme/.style={hv, draw=cblue, fill=cblue, text=white},
  he/.style={line width=0.8pt},
  heg/.style={cgray!70, line width=0.6pt},
  heme/.style={cblue, line width=1.2pt},
  hhid/.style={cred, line width=1.4pt, dash pattern=on 4pt off 2pt},
  hok/.style={cgreen, line width=1.8pt},
  hfail/.style={cred, line width=1pt, dash pattern=on 1.5pt off 1.5pt},
  harr/.style={-{Stealth[length=2.2mm]}, line width=0.8pt},
}

\newtheorem{theorem}{Theorem}
\newtheorem{lemma}[theorem]{Lemma}

\newtheorem{remark}[theorem]{Remark}

\newcommand{\congest}{\textsf{CONGEST}}

\newcommand{\nind}{\#_{\mathrm{ind}}}
\newcommand{\pos}{\mathrm{pos}}

\begin{document}

\title{Detecting Short Induced Paths and Cycles in \texorpdfstring{\congest}{CONGEST}}

\author{Julian Ewaied}
\affiliation{%
  \institution{Technion}
  \city{Haifa}
  \country{Israel}}
\email{jolian.ewaied@gmail.com}

\begin{abstract}
We study induced detection of short cycles and paths in \congest. Le Gall and Miyamoto show that \emph{induced} $C_k$ detection for $k\ge4$
requires $\tilde\Omega(n)$ rounds. We show tight bounds for $5\le k\le7$ by proving that randomized
$\tilde O(n)$-round algorithms exist. For $C_5$ and $C_6$, the algorithms can be derandomized at the cost of a
polylogarithmic factor. Our algorithms rely on the local-counting framework of Censor-Hillel and Ewaied,
and introduce new routing techniques to deterministically count and list copies of $\overline{C_k}$ in
$O(n\log n)$ rounds, which we prove is optimal up to a polylogarithmic factor. We also detect induced
$P_4$ and $P_5$ deterministically in $O(1)$ and $O(\Delta)$ rounds, matching the best randomized
algorithms. For $P_4$, we show that if the graph is induced-$P_4$-free, then the graph is
reconstructible at one vertex in $O(1)$ rounds, hence proving that induced-$P_4$-freeness
significantly simplifies many problems.
\end{abstract}

\ccsdesc[500]{Theory of computation~Distributed algorithms}
\ccsdesc[300]{Mathematics of computing~Graph algorithms}
\keywords{CONGEST, induced subgraph detection, induced cycles, induced paths, local counting}

\maketitle
\clearpage

\section{Introduction}\label{sec:intro}

Subgraph detection is a central problem in distributed graph algorithms~\cite{CH21}: given a fixed
graph $H$, the vertices of a network must decide whether the network contains a copy of $H$. We
study it in \congest{}~\cite{Pel00}, where in every round every vertex sends $O(\log n)$ bits to each
of its neighbors. The problem gains its significance from the implication of its output on the
complexity of many problems on the input graph. For example, excluding a fixed subgraph leads to
faster distributed algorithms for coloring~\cite{PS15,CPS17,HMP24}, finding large
cuts~\cite{HRSS17}, computing the girth~\cite{CFGLLO20} and computing a maximal independent
set~\cite{KS26}, and graphs without long induced cycles admit good low-congestion shortcuts, which
speed up global problems such as computing a minimum spanning tree~\cite{KKOI19}.

A copy of $H$ is \emph{induced} if its vertices induce exactly $H$: the edges of
$H$ must be present, and the non-edges of $H$ must be absent. Induced copies are much harder to
detect. A path, or more generally a tree, on $k$ vertices that need not be induced can be detected
in $O(1)$ rounds~\cite{AYZ95,EFF17,KR17}, whereas Miyamoto~\cite{Miy25} showed that detecting an
induced path on $k$ vertices takes $\tilde\Omega(n^{2-1/d})$ rounds for every $d\ge1$ and $k\ge11d$;
for example, an induced path on $22$ vertices already takes $\tilde\Omega(n^{3/2})$ rounds.

Detecting small cliques~\cite{IG17,CPZ19,CS19,EFF22,CCLL21},
cycles~\cite{DKO14,KR17,FGKO18,EFF22,CFGLLO20} and paths~\cite{EFF17,KR17} in \congest{} has been
studied extensively, and the induced versions of cycles~\cite{LGM21,NK21} and
paths~\cite{NK21,Miy25,CE26} have recently been studied as well. For induced cycles, the only length
for which a tight bound is known is four: an induced $C_4$ can be detected in $O(n)$ rounds by
sending the neighbor list to all neighbors, which matches the $\Omega(n/\log n)$ lower bound of Le
Gall and Miyamoto~\cite{LGM21} for induced cycles of every length $k\ge4$ up to polylogarithmic factors. For $C_5$, $C_6$ and
$C_7$, they showed that reductions from two-party communication complexity cannot prove a lower bound
of $\tilde\Omega(n^{1+\varepsilon})$ rounds. We show that this is because these cycles can be
detected in $\tilde O(n)$ rounds, matching the lower bound. For $C_5$ and $C_6$, our algorithms can be derandomized at the cost of a polylogarithmic factor.

Algorithms for non-induced cycles do not help here. Every cycle of constant length can be detected
in $O(n)$ rounds using representative families (Theorem~5 of~\cite{KR17}), which is optimal up to a logarithmic factor for odd
cycles~\cite{DKO14}, and even cycles can be detected in sublinear
time~\cite{DKO14,FGKO18,EFF22,CFGLLO20}; for instance, a $C_4$ can be detected in $\tilde O(\sqrt n)$
rounds~\cite{DKO14}, while an induced $C_4$ takes $\tilde\Omega(n)$ rounds~\cite{LGM21}. The
sublinear algorithms rely on the fact that graphs with many edges contain even cycles, so a vertex
that receives too many messages may conclude that a cycle exists without finding one; a dense graph,
however, may contain no induced cycle at all, as a clique shows. Moreover, these algorithms grow paths
one edge at a time, and a vertex that extends a path checks only the edge to its predecessor, so a
chord between two vertices that are far apart on the cycle goes unnoticed.
Representative families are also not useful in the induced case, since a representative family for
the induced case needs to be large, as discussed in~\cite{CE26}.

For $P_4$ and $P_5$, the fastest known algorithms are randomized~\cite{CE26}. They use \emph{local
counting}: every vertex picks a random color, and every vertex counts, modulo $2$, the induced paths
through it whose vertex sets are colorful, that is, contain one vertex of each color. If $G$ contains
an induced path, then some vertex finds an odd count with constant probability, and $O(\log n)$
independent colorings make the error probability small. For non-induced patterns, color coding is
derandomized with perfect hash families~\cite{NSS95}: for a constant $k$, a fixed family of
$O(\log n)$ colorings such that every set of $k$ vertices is colorful under at least one of them.
Such a family does not derandomize local counting, which needs an \emph{odd number} of colorful copies
rather than at least one: Appendix~\ref{app:hash} shows that every fixed family of colorings that
makes the parity test succeed on every graph contains $\Omega(n)$ colorings. Our deterministic
algorithms therefore take a different route.

\paragraph{Hidden pairs.} After every vertex has sent its list of neighbors to its neighbors, which
takes $O(\Delta)$ rounds, where $\Delta$ is the maximum degree, a vertex $v$ knows whether two
vertices are adjacent whenever one of them lies in $N[v]$, the closed neighborhood of $v$. A pair of
vertices of a copy is \emph{hidden} from $v$ if neither of them lies in $N[v]$. In induced $P_4$ and
$C_4$, some vertex of every copy has no hidden pair, so it can check the copy alone. In induced $P_5$
and in induced $C_5$, $C_6$ and $C_7$, every vertex of every copy has a hidden pair; in a copy
$a,b,c,d,e$ of $C_5$, for example, the pair $\{c,d\}$ is hidden from $a$. The vertices of a copy jointly
know all its pairs, but no single vertex does, and moving the missing information to one vertex can
congest the network.

\subsection{Our results}

We resolve the hidden pairs of short induced paths and cycles. We begin with $P_4$, where we match the randomized state-of-the-art deterministically.
\begin{theorem}\label{thm:p4}
Induced $P_4$ can be detected deterministically in $O(1)$ rounds in \congest{}.
\end{theorem}

The same algorithm reveals more than a copy: if no induced $P_4$ exists, one vertex
learns the entire network.
\begin{theorem}\label{thm:learn}
There is a deterministic $O(1)$-round \congest{} algorithm after which, if $G$ has no induced $P_4$, one vertex knows $G$. Moreover, on graphs with no induced $P_4$, every problem whose output has
$O(\log n)$ bits per vertex can be solved deterministically in $O(1)$ rounds.
\end{theorem}

This is significant beyond induced-$P_4$ detection itself. It shows that detecting this one forbidden
subgraph exposes enough structure to give a dramatic speedup for many other problems. This is another example of the
importance of subgraph detection: understanding a single small forbidden pattern can change the
complexity of a broad class of problems.

We extend the technique behind this result to factorial hereditary classes in
Appendix~\ref{app:hereditary}. This includes significant graph classes such as permutation graphs
and interval graphs~\cite{KNR92}.

\begin{theorem}\label{thm:hereditary}
Let $\mathcal{G}$ be a factorial hereditary class with an adjacency labeling scheme with labels of
$O(\log n)$ bits. There is a deterministic $O(n)$-round \congest{} algorithm in which all vertices
accept if $G\in\mathcal{G}$ and some vertex rejects otherwise. If $G\in\mathcal{G}$, one vertex knows
$G$ at the end.
\end{theorem}

As a byproduct, if the input graph belongs to a given factorial hereditary class $\mathcal{G}$, then it
can be reconstructed in one round of the broadcast congested clique with deterministic $O(\log n)$-bit
messages (Lemma~\ref{lem:sketch} and Appendix~\ref{app:hereditary}). Let $\mathcal{G}_n$ be the set of
graphs in $\mathcal{G}$ on $n$ labeled vertices. To the best of our knowledge, the best previous
deterministic one-round algorithm for an arbitrary factorial hereditary class $\mathcal{G}$ is the
algorithm of~\cite{MPRT20} that applies to every class of graphs, and it uses
$O(\sqrt{\log|\mathcal{G}_n|\log n}+\log n)$-bit messages, which is $O(\sqrt{n}\log n)$ bits when
$\mathcal{G}$ is factorial. Our message length matches that of the randomized one-round algorithm
of~\cite{MPRT20}, which also rejects graphs outside $\mathcal{G}$ and uses
$O(\max_{k\le n}\log|\mathcal{G}_k|/k+\log n)$-bit messages for every hereditary class $\mathcal{G}$, that
is, $O(\log n)$ bits when $\mathcal{G}$ is factorial. Since every one-round algorithm requires
$\Omega(\log|\mathcal{G}_n|/n)$-bit messages~\cite{MPRT20}, our bound is optimal whenever
$|\mathcal{G}_n|=2^{\Omega(n\log n)}$, as for cographs.

We also match the state-of-the-art randomized result for induced $P_5$ with a
deterministic algorithm.
\begin{theorem}\label{thm:p5}
Induced $P_5$ can be detected deterministically in $O(\Delta)$ rounds in \congest{}.
\end{theorem}

We then turn from paths to cycles and answer the question of~\cite{LGM21} for lengths
five to seven.
\begin{theorem}\label{thm:c5}\label{thm:c6}\label{thm:c7}
For every constant $c$, the following hold in \congest{}.
\begin{enumerate}
  \item Induced $C_5$ can be detected by a randomized algorithm with one-sided error in $O(n)$ rounds,
    with failure probability at most $1/n^c$, and deterministically in $O(n\log n)$ rounds.
  \item Induced $C_6$ can be detected by a randomized algorithm with one-sided error in $O(n)$ rounds,
    with failure probability at most $1/n^c$, and deterministically in $O(n\log^2 n)$ rounds.
  \item Induced $C_7$ can be detected by a randomized algorithm with one-sided error in
    $O(n\log n)$ rounds, with failure probability at most $1/n^c$.
\end{enumerate}
\end{theorem}

Together with the lower bound of~\cite{LGM21} and the $O(n)$-round algorithm for $C_4$,
Theorem~\ref{thm:c5} shows that detecting an induced $C_k$ takes
$\tilde\Theta(n)$ rounds for every $4\le k\le7$.

To detect induced $C_7$, we require a count of the number of copies of $\overline{C_7}$ in the graph,
and hence we develop a new routing technique and prove the following theorem.

\begin{theorem}\label{thm:qh}
For every fixed $h\ge5$, there exists a deterministic algorithm that can list, count, or detect
(induced or non-induced) copies of $\overline{C_h}$ in $O(n\log n)$ rounds in \congest{}.
\end{theorem}

This round complexity is matched, up to logarithmic factors, by the following lower bound.
\begin{theorem}\label{thm:qh-lower}
For every fixed $h\ge5$, any (possibly randomized) algorithm that detects an induced
$\overline{C_h}$ with
error probability at most $1/3$ requires $\Omega(n/\log n)$ rounds in \congest{}.
\end{theorem}

We prove Theorem~\ref{thm:qh-lower} in Appendix~\ref{app:qh-lower}.

\subsection{Technical overview}\label{sec:overview}

\paragraph{Guess and Verify.} For induced $P_4$, we guess the hidden pairs and then verify them.
The graphs with no induced $P_4$ are the \emph{cographs}~\cite{CLS81}. Every cograph on at
least two vertices is either the disjoint union of two smaller cographs or their \emph{join}, in
which every vertex of one is also adjacent to every vertex of the other. Repeating this
decomposition gives the \emph{cotree}~\cite{CLS81}, a rooted tree whose leaves are the vertices and
whose internal nodes are labeled \emph{union} or \emph{join}, such that two vertices are adjacent
exactly when their lowest common ancestor is a join node.
First, every vertex sends a short sketch of its neighborhood to a vertex we refer to as the root.
The sketches determine a unique cograph $H$ that can match them. A graph that is not
induced-$P_4$-free might, however, produce sketches that match some cograph, and thus the vertices
verify that $G=H$. To do that, we define an adjacency label $\lambda(v)$ as a string such that the
existence of an edge $\{u,v\}$ can be determined from $\lambda(u)$ and $\lambda(v)$. Every
cograph has an adjacency labeling of size $O(\log n)$, since cographs are permutation graphs~\cite{BBL98}. The
root computes for each vertex its adjacency label in the cograph $H$ and sends each vertex its
adjacency label, which then verifies that its neighbors in $G$ are all neighbors in $H$, confirming
that $E(G)\subseteq E(H)$. A degree check can then verify that $E(G)=E(H)$. To do all this in
$O(1)$ rounds, we use a spanning tree of depth
two in which every child of the root has at most one child; every connected cograph has such a
tree~\cite{MRR21}, and we build it deterministically in $O(1)$ rounds or find an induced $P_4$.
We note that Miyamoto~\cite{Miy25} uses a random communication tree that exists for any graph of diameter 2 to use the random sketches of Kari, Matamala, Rapaport and Salo~\cite{KMRS15}. Our algorithm improves their result by implementing a more efficient tree, and a deterministic sketch computation. 

\paragraph{Comparing through representatives ($P_5$).} In an induced $P_5$ $x,a,b,c,d$, the pair
$\{x,d\}$ is hidden from the middle vertex $b$. For each such $b$, we prove that either $b$ can tell that
an induced $P_5$ exists, or it suffices to send one representative $d$ to the vertex $a$ for each
neighbor $c$ of $b$. It therefore only remains to verify that there is no
$x\in N(a)\setminus N(d)$, which can be done locally by $a$ after receiving all neighbors of its
neighbors in $O(\Delta)$ rounds.

\paragraph{Counting with cancellations ($C_5$, $C_6$, $C_7$).} In an induced cycle of length five
to seven, no vertex can check an induced copy alone, so we count \emph{non-induced} copies instead.
Fix a pattern $H$ on the vertex set $[k]=\{1,\dots,k\}$, and color every vertex of $G$ with a color
in $[k]$, or with an extra color $\bot$ that marks vertices that are removed from the graph. Let
$F$ be some graph on $[k]$, and let $\#F$ be the number of colorful non-induced copies of
$F$.

We denote the number of colorful induced copies of $H$ by $\nind H$. We note that $\nind H$ is a linear combination
of the numbers $\#F$, over the graphs $F$ on $[k]$, up to isomorphism, that contain a non-induced
copy of $H$. The coefficients are $\pm s_H(F)$, where $s_H(F)$ is the number of such copies
(Equation~\eqref{eq:in-ex}). This change of basis is classical in centralized counting~\cite{KKM00,CDM17},
and Censor-Hillel and Ewaied~\cite{CE26} detect induced paths using this method. Sometimes counting
all such graphs with $s_H(F)\ne0$ is hard, and hence we count modulo some prime $p$ such that
$s_H(F)\equiv0\pmod p$ for the graphs $F$ that are hard to count. Since the coloring is random, we prove that if an induced copy exists, then the probability that $\nind H$ is
nonzero modulo $p$ is at least constant (Lemma~\ref{lem:noncancel}).

For $H=C_k$, three local counters handle most of the graphs $F$ with $s_H(F)\ne0$ in $O(n)$ rounds
(see Lemma~\ref{lem:counters}). For $C_5$, they handle all of them, so no cancellation is needed. For
$C_6$, the only graph that they miss is the triangular prism, for which
$s_H(F)=3\equiv0\pmod3$. For $C_7$, modulo $2$, the only exception is $\overline{C_7}$, which we
handle separately.

\paragraph{Transfer or certify ($\overline{C_h}$).} A vertex $v$ of a copy of $\overline{C_h}$ sees
every pair of the
copy except one: the hidden pair $\{u,w\}$ joining its two cycle neighbors (Figure~\ref{fig:hidden}).
Both $u$ and $w$ are at distance at most two from $v$, so $v$ could check this pair if it received
the list of neighbors of $u$ through a common neighbor. Sending every vertex
the lists of all vertices at distance two, however, may require a single edge to carry $\Theta(n^2)$
edge identifiers. We therefore seek alternative counting methods.

\paragraph{Local checks.} Local corrections are discussed in~\cite{CE26}. One method to compute local corrections is via counting triangles repeatedly with weights. This splits a
copy into pieces that share at most two vertices, namely the endpoints of a shared edge. However,
after removing any three vertices of $\overline{C_7}$, the remaining vertices cannot be split into
two parts with no edge between them, so splitting a copy requires at least four shared vertices.

\paragraph{Learning the three-hop neighborhood.} A natural direction is to collect the three-hop neighborhood, which includes all edges of $\overline{C_h}$. The algorithm of~\cite{Miy25} follows this direction. Vertices are randomly partitioned into $\Theta(\sqrt{m/n})$ sets, such that with high probability the cut between any pair of sets is of size at most $O(n)$, and given that an induced-$P_5$-free graph has bounded diameter, one neighbor of the maximum-degree vertex can learn and forward one such cut to it in $O(n)$ rounds. Given the maximality of the degree, at least one neighbor can uniquely represent each cut. This however does not work for our case. A $\overline{C_h}$-free graph does not necessarily have a bounded diameter, and hence one vertex cannot learn the whole graph in $o(D)$ rounds due to indistinguishability. On the other hand, if an arbitrary vertex wants to learn edges in its three-hop neighborhood, its degree might be too small to receive all edges. 

Expander decompositions~\cite{CPZ19,CS19,CCLL21} take a different approach of routing the edges
within small clusters with high conductance. The clique-listing algorithm first increases the average
degree of a cluster by eliminating low-degree vertices. This can be done by sending the short lists
of neighbors of low-degree vertices to all of their neighbors, which in turn acknowledge every shared
neighbor, hence exposing the induced graph on the neighbors of each low-degree vertex quickly, which
is sufficient to learn every clique that includes it. This, however, does not work for
$\overline{C_h}$ since a
vertex is not connected to its successor and predecessor, and hence cannot share its list with them,
preventing the initial low-degree elimination and hence not allowing a high-degree cluster guarantee.

\paragraph{Our technique. } We use a flow-based routing to ensure all edges are utilized as much as
possible, deterministically. Each vertex computes a flow value that represents a routing of edge
identifiers in the three-hop neighborhood from vertices in its two-hop neighborhood. Some vertices
might fail to send their whole neighbor list, and trying to fully send all lists might require
$\Theta(n^2)$ rounds. Instead, we show that incident edges whose other endpoint is a neighbor of
failing vertices are the only edges of potential copies of $\overline{C_h}$. Hence, we prove
that the
list of edge identifiers that need to be routed shrinks exponentially and after $O(\log n)$ stages,
all lists are empty, and hence all copies are counted.

\subsection{Related work}\label{sec:related}

\paragraph{Subgraph detection.} Censor-Hillel~\cite{CH21} surveys a wide variety of results on subgraph detection in the distributed setting. Trees on $k$ vertices can be detected in $O(1)$ rounds with color
coding~\cite{AYZ95,EFF17}, and deterministically with representative families~\cite{KR17}, which
also detect cycles of every constant length in $O(n)$ rounds. Even cycles of constant length can be
detected in sublinear time~\cite{CFGLLO20,EFF22}, and triangles can be detected and listed in
sublinear time~\cite{IG17}, and faster through expander decompositions~\cite{CPZ19,CS19}. Expander
decompositions also list cliques on $p$ vertices in $\tilde O(n^{1-2/p})$ rounds for every constant
$p\ge4$~\cite{CCLL21}, which is tight~\cite{FGKO18}. Every graph
$H$ on $k$ vertices, and every induced copy of it, can be detected in $\tilde O(n^{2-2/(3k+1)})$
rounds~\cite{EFF22}, and some graphs require $\tilde\Omega(n^{2-\Theta(1/k)})$
rounds~\cite{FGKO18}. 

\paragraph{Induced subgraphs.} Besides the lower bounds of~\cite{LGM21,Miy25} discussed above,
Nikabadi and Korhonen~\cite{NK21} showed that deciding whether a network with a fixed coloring
contains a colorful induced $P_k$ takes $\Omega(n/\log n)$ rounds for $k\ge7$, so color coding alone
does not give sublinear algorithms for long induced paths. Theorem~11 of~\cite{Miy25} strengthens this
for the ordered variant, where the colors must appear in order along the path: ordered induced
$P_k$ detection takes $\tilde\Omega(n)$ rounds for every $k\ge5$. Censor-Hillel and
Ewaied~\cite{CE26} introduced local counting, which detects induced $P_4$ in $O(1)$ rounds and
induced $P_5$ in $O(\Delta)$ rounds with randomized algorithms, by counting colorful paths modulo $2$
with local corrections. Our counting for cycles builds on their approach.

\paragraph{Reconstruction and certification.} In the broadcast congested clique, every hereditary
class can be reconstructed in one round with randomized messages whose length depends on the number
of graphs in the class~\cite{MPRT20}, and Kari, Matamala, Rapaport and Salo~\cite{KMRS15} gave such
messages for cographs. Our verification step is a proof-labeling scheme~\cite{KKP10} in which the
root acts as the prover; its labels are those of Jauregui, Montealegre and Rapaport~\cite{JMR22} for
permutation graphs. Montealegre, Ram\'irez-Romero and
Rapaport~\cite{MRR21} gave a distributed interactive proof for cographs, which uses the spanning trees
of depth two that we build in Section~\ref{sec:p4}.

\section{Preliminaries}\label{sec:prelim}

\paragraph{Model.} The network is a connected graph $G=(V,E)$ with $n$ vertices. Every vertex has a
unique identifier of $O(\log n)$ bits, knows $n$, and initially knows the identifiers of its
neighbors. Computation proceeds in synchronous rounds, and in every round every vertex may send a
different message of $O(\log n)$ bits to each of its neighbors. At the
end, every vertex outputs \emph{accept} or \emph{reject}. In induced-$H$ detection, all vertices
accept if $G$ has no induced copy of $H$, and at least one vertex rejects otherwise. A randomized
algorithm has \emph{one-sided error} if all vertices accept whenever $G$ has no induced copy; it
\emph{fails} if $G$ has an induced copy and all vertices accept.

\paragraph{Graphs.} We write $N(v)$ for the set of neighbors of a vertex $v$, $N[v]=N(v)\cup\{v\}$,
and $G[U]$ for the subgraph induced by a set $U$ of vertices. An \emph{isomorphism} from a
graph $H$ to a graph $H'$ is a bijection $\varphi\colon V(H)\to V(H')$ such that $\{u,v\}\in E(H)$
if and only if $\{\varphi(u),\varphi(v)\}\in E(H')$, and $H$ is \emph{isomorphic} to $H'$ if such a
bijection exists. An \emph{automorphism} of $H$ is an isomorphism from $H$ to itself, and
$\mathrm{Aut}(H)$ denotes the set of automorphisms of $H$. A \emph{non-induced copy} of $H$
is a pair $(X,A)$ of a vertex set $X$ and an edge set $A\subseteq E(G[X])$ such that the graph
$(X,A)$ is isomorphic to $H$; copies with the same vertex set and different edge sets are distinct.
It is an \emph{induced copy} if $A=E(G[X])$, and we then identify it with $X$. Copies in any other
graph, such as copies of $H$ in a graph $F$, are defined in the same way. We write $P_k$ and $C_k$ for the path and the cycle on
$k$ vertices, and $[k]=\{1,\dots,k\}$. Given a coloring
$c\colon V\to[k]\cup\{\bot\}$, a set of vertices is \emph{colorful} if its vertices have distinct
colors in $[k]$, and a copy is colorful if its vertex set is. A copy of a graph $H$ on $[k]$ is \emph{well-colored with respect to $H$} if $c$ is an
isomorphism from the copy to $H$. For graphs $H$ and $F$ on $[k]$, let $s_H(F)$ be the number of
edge sets $A\subseteq E(F)$ such that $([k],A)$ is isomorphic to $H$, that is, the number of
non-induced copies of $H$ in $F$.

\section{Short induced paths}\label{sec:paths}

In this section we prove Theorems~\ref{thm:p4}, \ref{thm:learn} and~\ref{thm:p5}.

\subsection{Induced \texorpdfstring{$P_4$}{P4}}\label{sec:p4}

A graph has no induced $P_4$ exactly when it is a \emph{cograph}~\cite{CLS81}, which provides a simple structural characterization of graphs that have no induced $P_4$. Our algorithm works in three stages. 
\begin{enumerate}[label=(\arabic*)]
  \item \textbf{Routing. } The vertices build a spanning tree over which every vertex can send one message to the root in $O(1)$ rounds, which we call a \emph{load-one tree}.
  \item \textbf{Guessing. } Each vertex sends a deterministic sketch of its neighborhood to the root, and the root finds the cograph $H$ that matches the sketches.
  \item \textbf{Verifying. } The root sends every vertex a label of two numbers that describes its adjacencies in $H$, and the vertices check that $G=H$. These labels are guaranteed to exist since cographs are \emph{permutation graphs}~\cite{BBL98}.
\end{enumerate}

In each of these stages, if the required structure does not exist, the vertices reject. 

\paragraph{The tree.} A \emph{load-one tree} is a spanning tree of depth at most two in which every
child of the root has at most one child. Over such a tree, every vertex can send a message to the
root, and the root can send a different message to every vertex, in $O(1)$ rounds. Every connected
cograph has a load-one tree~\cite{MRR21}.

\begin{figure}[t]
\centering
\begin{tikzpicture}[scale=0.85, every node/.style={transform shape}]
  \node[hv, fill=cblue!18] (r) at (2.375,2.6) {$r$};
  \foreach \j in {1,...,6} \node[hv] (u\j) at ({0.95*(\j-1)},1.3) {$u_{\j}$};
  \foreach \j in {1,2,3} \node[hv, fill=corange!15] (l\j) at ({0.95*(\j-1)},0) {$\ell_{\j}$};
  \begin{scope}[on background layer]
    \node[fit=(u1)(u4), draw=cgreen, rounded corners=6pt, fill=cgreen!8, inner xsep=13pt,
      inner ysep=4pt] (Sbox) {};
    \node[fit=(l1)(l3), draw=corange, rounded corners=6pt, fill=corange!8, inner xsep=13pt,
      inner ysep=4pt] (Lbox) {};
  \end{scope}
  \node[text=cgreen!70!black, anchor=east] at (Sbox.west) {$S$};
  \node[text=corange, anchor=east] at (Lbox.west) {$L$};
  \foreach \j in {1,...,4}
    \node[font=\scriptsize, text=cgreen!70!black] at ($(u\j)+(-0.47,0)$) {$\j$};
  \foreach \j in {1,2,3}
    \node[font=\scriptsize, text=corange] at ($(l\j)+(-0.47,0)$) {$\j$};
  \foreach \j in {1,...,4} \foreach \k in {1,2,3} {
    \ifnum\j=\k\relax\else\draw[heg, dashed] (u\j) -- (l\k);\fi
  }
  \draw[heg, dashed] (u5) -- (u6);
  \foreach \j in {1,...,6} \draw[heme] (r) -- (u\j);
  \foreach \j in {1,2,3} \draw[corange, line width=1.2pt] (u\j) -- (l\j);
  \node[font=\small, text=cgray, anchor=west] at (5.7,2.6) {depth $0$: the root $r$};
  \node[font=\small, text=cgray, anchor=west] at (5.7,1.3) {depth $1$: $N(r)$};
  \node[font=\small, text=cgray, anchor=west] at (5.7,0) {depth $2$: $L=V\setminus N[r]$};
\end{tikzpicture}
\caption{A load-one tree: every vertex of $L$ has a distinct parent in $S$.}
\Description{The root is joined to its neighbors, and distinct vertices of $S$ are matched to the
vertices of $L$.}
\label{fig:loadone}
\end{figure}
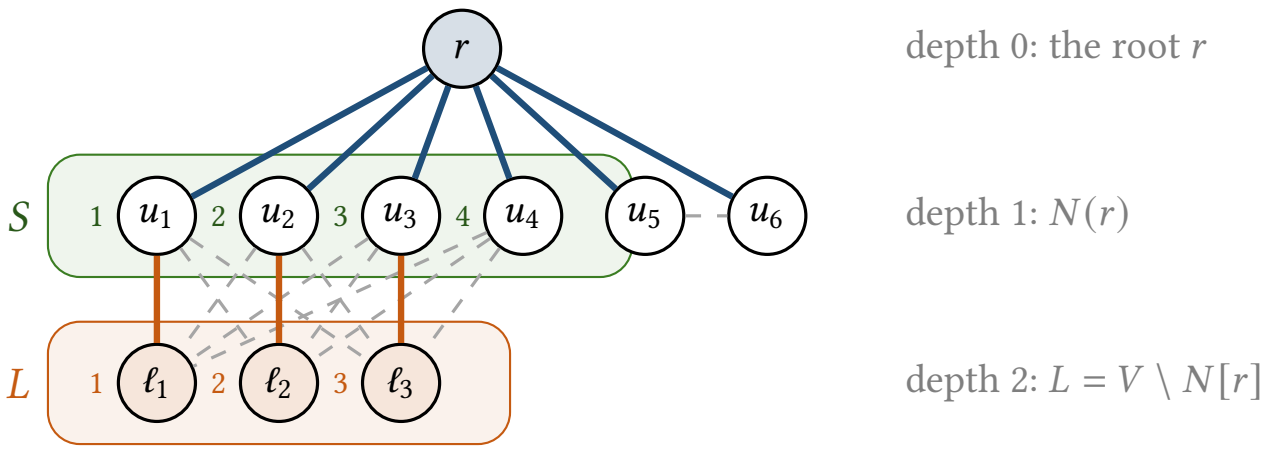

The first step is to build this tree without knowing in advance whether $G$ is a
cograph.
\begin{lemma}\label{lem:loadone}
There is a deterministic $O(1)$-round algorithm in which either some vertex rejects, and then $G$
contains an induced $P_4$, or the vertices build a load-one tree.
\end{lemma}

\begin{proof}
\emph{Root election.} Order the vertices by degree, with ties broken by identifiers. In two rounds,
every vertex learns the largest vertex in this order within distance two of it, and in a third round,
neighbors compare their answers. If
two neighbors $u$ and $v$ have different answers, then an induced $P_4$ exists and the vertex $v$ rejects. Otherwise, since $G$ is connected, all vertices have the same answer $r$, which is a vertex of maximum degree within
distance two of every vertex.

\emph{Computing levels.} Let $L=V\setminus N[r]$ and $S=\{u\in N(r): L\subseteq N(u)\}$. Every vertex knows whether it lies in $L$ and tells its neighbors. The vertex $r$ sends $|L|=n-1-|N(r)|$ to its neighbors, and every
neighbor $u$ of $r$ tells $r$ whether $|N(u)\cap L|=|L|$, that is, whether $u\in S$. We claim that if $G$ is a cograph, then $|S| \geq |L|$. Hence, if $|S|<|L|$, $r$ rejects. Otherwise, $r$ sends every $u\in S$ its rank in $S$ by identifier, and the vertex of rank $j\le|L|$, which knows $L$, takes the vertex of rank $j$ in $L$ as its only child. Every vertex of $L$ gets exactly one parent, and together with the edges between $r$ and its neighbors, this gives a load-one tree (Figure~\ref{fig:loadone}).

It remains to show that $|S|\ge|L|$ if $G$ is a cograph. We assume that $n\ge2$. Since $G$ is a
connected cograph, its complement is disconnected by Theorem~2 of~\cite{CLS81}, and hence it is built by connecting every pair of vertices from two smaller cographs. Let $A,B$ be the
sets of vertices of these subgraphs such that $r\in A$; every vertex of $A$ is adjacent to every
vertex of $B$, and in particular $L\subseteq A$. Every vertex of $B$ is adjacent to $r$ and to
all of $L$, so $B\subseteq S$. Every vertex of $B$ has degree at least $|A|$, and $r$ has degree
$|A|-1-|L|+|B|$, so the maximality of the degree of $r$ gives $|L|<|B|\le|S|$.
\end{proof}

\paragraph{Sketches.} Name the vertices $1,\dots,n$, and let $x_v\in\mathbb{F}_2^n$ be the indicator
vector of $N(v)$. A \emph{sketch} of $N(v)$ is a vector $M_vx_v$, for a fixed matrix $M_v$ over
$\mathbb{F}_2$.

The following lemma proves that a set of neighborhood sketches can allow the root to identify a unique cograph that matches them. 

\begin{lemma}\label{lem:sketch}
There are matrices $M_1,\dots,M_n$ over $\mathbb{F}_2$, with $O(\log n)$ rows and $n$ columns, such that any two distinct cographs $G_1$ and $G_2$ on $[n]$ differ in the sketch of some
vertex, that is, $M_vx_v(G_1)\ne M_vx_v(G_2)$ for some $v$.
\end{lemma}

\begin{proof}
Choose every matrix $M_v$ independently and uniformly at random among the matrices over $\mathbb{F}_2$
with $t=\lceil5\log_2n\rceil+1$ rows and $n$ columns. We show that, with positive probability, every
two distinct cographs on $[n]$ differ in the sketch of some vertex; hence some fixed family of
matrices has this property. Fix two distinct cographs $G_1$ and $G_2$ on $[n]$, and let $D$ be the set of vertices whose
neighborhoods in $G_1$ and $G_2$ differ. For every vertex $v$, let
$z_v=x_v(G_1)+x_v(G_2)$, so that $M_vx_v(G_1)=M_vx_v(G_2)$ exactly when $M_vz_v=0$.

Fix $v\in D$. Since $z_v\ne0$, let $j^\star$ be the first coordinate of $z_v$ that is $1$, and let
$M_v^{(j)}$ denote the $j$th column of $M_v$. Then
\[
  M_vz_v=M_v^{(j^\star)}+\sum_{j\ne j^\star:\ z_{v,j}=1}M_v^{(j)}.
\]
This value is $0$ exactly when
$M_v^{(j^\star)}=\sum_{j\ne j^\star:\ z_{v,j}=1}M_v^{(j)}$. Since
$M_v^{(j^\star)}$ is independently and uniformly chosen from $2^t$ options,
$M_vz_v=0$ with probability $2^{-t}$. The vertices outside $D$ have $z_v=0$, so $G_1$ and $G_2$ have
the same sketches exactly when $M_vz_v=0$ for every $v\in D$. Since the matrices of different vertices
are independent, this happens with probability $2^{-td}$, and this event depends only on $D$,
$G_1[D]$ and $G_2[D]$.

There are at most $\binom nd\le n^d$ sets $D$ with $|D|=d$, and since $G_1[D]$ and $G_2[D]$ are cographs,
there are at most $(d!)^2\le d^{2d}$ choices for each of them, since cographs are permutation
graphs~\cite{BBL98}. A union bound
over all these choices, using $d\le n$ and $2^t\ge2n^5$, gives
\begin{align*}
  \Pr\bigl[\text{two distinct cographs have the same sketches}\bigr]
  &\le\sum_{d=2}^{n}n^{d}\,d^{4d}\,2^{-td}\\
  &\le\sum_{d=2}^{n}\bigl(n^{5}\,2^{-t}\bigr)^{d}\le\sum_{d=2}^{\infty}2^{-d}=\frac12<1.
\end{align*}
Hence a suitable family of matrices exists. It depends only on $n$, so every vertex can find the first
suitable family in a fixed order by a local computation.
\end{proof}

\paragraph{Adjacency Labels.} Cographs are permutation graphs of separable permutations~\cite{BBL98}. Thus, there exist two linear orders $<_1, <_2$ such that $u,v\in V$ are adjacent if and only if the two orders disagree on them, that is, $u<_1v$ exactly when $v<_2u$. Given a cograph $H$, we can therefore find the two linear orders and compute the adjacency label $\lambda_H(v) = (\pos_1(v), \pos_2(v))$, where $\pos_i(v)$ is its rank in the ordering $<_i$. Vertices can then send their label $\lambda_H(v)$ to their neighbors, and infer edges incident to them in $H$. Each adjacency label is of length $2\log n$. 

We are now ready to prove Theorem~\ref{thm:p4}.
\begin{proof}[Proof of Theorem~\ref{thm:p4}]
The vertices run the algorithm of Lemma~\ref{lem:loadone}. If no vertex rejects, they use the load-one
tree as follows. The root names the vertices $1,\dots,n$ and tells every vertex its name, and neighbors
exchange their names. Every vertex computes, by the same local computation, the first family of
matrices in a fixed order that satisfies Lemma~\ref{lem:sketch}, and sends its degree and its sketch
$M_vx_v$, of $O(\log n)$ bits to the root. The root looks for a cograph $H$ on $[n]$ with these
sketches, and rejects if there is none. Otherwise, it computes $\lambda_H(v)$ for every $v\in V$, and
sends it to $v$. Every vertex sends its label to its neighbors, and rejects if one of its neighbors
is not adjacent to it in $H$. Finally, the root collects the degrees of all vertices over the load-one tree and rejects if
$\sum_v|N(v)|\ne2|E(H)|$. Over the load-one tree, every step takes $O(1)$ rounds.

If no vertex rejects, then every edge of $G$ is an edge of $H$, and the two graphs have the same number
of edges, so $G=H$. Hence $G$ is a cograph, so it has no induced $P_4$, and the root knows $G$.
Conversely, if $G$ is a cograph, then no vertex rejects in Lemma~\ref{lem:loadone}, the root finds
$H=G$ by Lemma~\ref{lem:sketch}, and every check passes.
\end{proof}

Given that the root has verified $H=G$, the proof of Theorem~\ref{thm:learn} is immediate. 

\begin{proof}[Proof of Theorem~\ref{thm:learn}]
The vertices run the algorithm of Theorem~\ref{thm:p4}. If $G$ has no induced $P_4$, then no vertex
rejects, and the root of the load-one tree knows $G$ at the end. To solve a problem whose output has
$O(\log n)$ bits per vertex, the root computes all outputs locally and sends every vertex its output
over the load-one tree, in $O(1)$ rounds.
\end{proof}

\subsection{Induced \texorpdfstring{$P_5$}{P5}}\label{sec:p5}

For induced $P_4$, a simple algorithm sends the list of neighbors of all neighbors in
$O(\Delta)$ rounds, such that one vertex of each induced $P_4$ can fully see the induced subgraph on its vertices,
$a,b,c,d$. A vertex $b$ only needs to tell whether there is a neighbor $x$ of
$a$ that is not adjacent to $b,c$ and $d$. For $b,c$ this is verifiable since $b$ has learned the
neighbor list of $c$. This leaves the task of verifying whether $x$ is a neighbor of $d$. Given a
vertex $d$, the vertex $a$ can verify that such an $x$ exists. However, sending all possible $d$ can
cost up to $O(\Delta^2)$ rounds. We therefore show with a more delicate analysis that either the set
of possible vertices $d$ can detect an induced $P_5$ themselves, or that $O(\Delta)$ representative
vertices $d$ suffice. We formulate this intuition with \emph{far sets}.

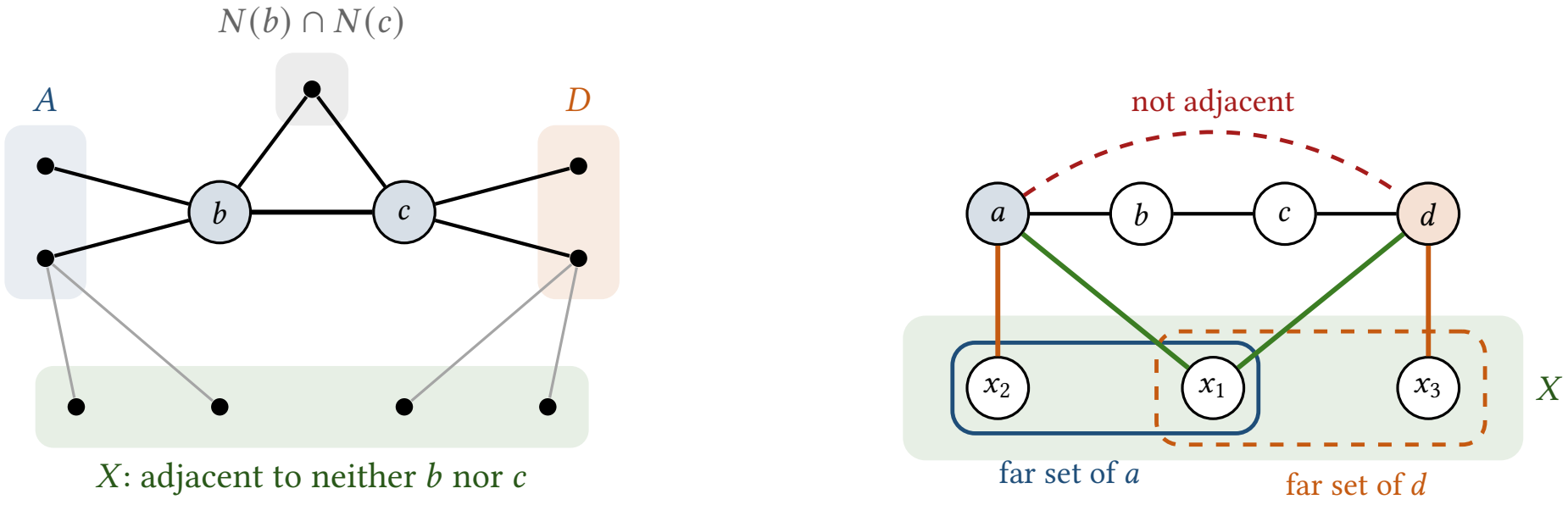
\begin{figure}[t]
\centering
\begin{subfigure}[b]{0.46\textwidth}
\centering
\begin{tikzpicture}[scale=0.8, every node/.style={transform shape},
  dot/.style={circle, fill=black, inner sep=1.7pt}]
  \node[hv, fill=cblue!18] (b) at (-0.9,0) {$b$};
  \node[hv, fill=cblue!18] (c) at (0.9,0) {$c$};
  \node[dot] (t) at (0,1.2) {};
  \node[dot] (a1) at (-2.6,0.45) {};
  \node[dot] (a2) at (-2.6,-0.45) {};
  \node[dot] (d1) at (2.6,0.45) {};
  \node[dot] (d2) at (2.6,-0.45) {};
  \node[dot] (x1) at (-2.3,-1.9) {};
  \node[dot] (x2) at (-0.9,-1.9) {};
  \node[dot] (x3) at (0.9,-1.9) {};
  \node[dot] (x4) at (2.3,-1.9) {};
  \begin{scope}[on background layer]
    \node[fit=(t), fill=cgray!15, rounded corners=4pt, inner sep=6pt,
      label={[text=cgray!80!black]above:$N(b)\cap N(c)$}] {};
    \node[fit=(a1)(a2), fill=cblue!10, rounded corners=4pt, inner sep=7pt,
      label={[text=cblue]above:$A$}] {};
    \node[fit=(d1)(d2), fill=corange!12, rounded corners=4pt, inner sep=7pt,
      label={[text=corange]above:$D$}] {};
    \node[fit=(x1)(x4), fill=cgreen!12, rounded corners=4pt, inner sep=7pt,
      label={[text=cgreen!70!black]below:$X$: adjacent to neither $b$ nor $c$}] {};
  \end{scope}
  \draw[line width=1.1pt] (b) -- (c);
  \draw[he] (b) -- (t) -- (c);
  \foreach \v in {a1,a2} \draw[he] (b) -- (\v);
  \foreach \v in {d1,d2} \draw[he] (c) -- (\v);
  \draw[heg] (a2) -- (x1);
  \draw[heg] (a2) -- (x2);
  \draw[heg] (d2) -- (x3);
  \draw[heg] (d2) -- (x4);
\end{tikzpicture}
\caption{The sets of an edge $\{b,c\}$.}
\label{fig:farsets-sets}
\end{subfigure}\hfill
\begin{subfigure}[b]{0.5\textwidth}
\centering
\begin{tikzpicture}[scale=0.8, every node/.style={transform shape}]
  \node[hv, fill=cblue!18] (a) at (-2.1,0) {$a$};
  \node[hv] (b) at (-0.7,0) {$b$};
  \node[hv] (c) at (0.7,0) {$c$};
  \node[hv, fill=corange!18] (d) at (2.1,0) {$d$};
  \node[hv] (x2) at (-2.1,-1.7) {$x_2$};
  \node[hv] (x1) at (0,-1.7) {$x_1$};
  \node[hv] (x3) at (2.1,-1.7) {$x_3$};
  \begin{scope}[on background layer]
    \node[fit=(x2)(x3), fill=cgreen!12, rounded corners=5pt, inner xsep=14pt, inner ysep=9pt]
      (Xbox) {};
  \end{scope}
  \node[text=cgreen!70!black, anchor=west] at (Xbox.east) {$X$};
  \node[fit=(x2)(x1), draw=cblue, line width=0.9pt, rounded corners=5pt, inner sep=3pt] (Fa) {};
  \node[fit=(x1)(x3), draw=corange, line width=0.9pt, dashed, rounded corners=5pt, inner sep=5.5pt]
    (Fd) {};
  \node[text=cblue, font=\small, anchor=north] at ($(Fa.south)+(-0.35,-0.12)$) {far set of $a$};
  \node[text=corange, font=\small, anchor=north] at ($(Fd.south)+(0.35,-0.12)$) {far set of $d$};
  \draw[he] (a) -- (b) -- (c) -- (d);
  \draw[cred, line width=0.9pt, dashed] (a) to[bend left=35]
    node[above, font=\small] {not adjacent} (d);
  \draw[corange, line width=1.1pt] (a) -- (x2);
  \draw[cgreen, line width=1.1pt] (a) -- (x1);
  \draw[cgreen, line width=1.1pt] (d) -- (x1);
  \draw[corange, line width=1.1pt] (d) -- (x3);
\end{tikzpicture}
\caption{The far sets of $a$ and $d$.}
\label{fig:farsets-p5}
\end{subfigure}
\caption{The sets and far sets associated with an edge $\{b,c\}$.}
\Description{The left panel shows $A$, $D$ and $X$; the right panel compares the far sets of
$a\in A$ and $d\in D$.}
\label{fig:farsets}
\end{figure}

For an edge $\{b,c\}$ of $G$, let $A=N(b)\setminus N[c]$, $D=N(c)\setminus N[b]$ and
$X=V\setminus(N[b]\cup N[c])$. Let $J_{b,c}$ be the bipartite graph on $A\cup D$ in which $a\in A$
and $d\in D$ are adjacent if $\{a,d\}\notin E$, that is, if $a,b,c,d$ is an induced $P_4$. The
\emph{far set} of a vertex $u\in A\cup D$ is $N(u)\cap X$ (see Figure~\ref{fig:farsets}).

The far sets capture exactly the obstruction to being induced-$P_5$-free.
\begin{lemma}\label{lem:farsets}
The graph $G$ has no induced $P_5$ if and only if, for every edge $\{b,c\}$, all vertices of every
connected component of $J_{b,c}$ have the same far set.
\end{lemma}

\begin{proof}
Suppose that $\{a,d\}$ is an edge of $J_{b,c}$ and that some vertex $x$ lies in the far set of $a$ but not
in that of $d$. Then $x$ is adjacent to $a$ and to none of $b$, $c$ and $d$, so $x,a,b,c,d$ is an
induced $P_5$; the case of a vertex in the far set of $d$ only is symmetric. Hence, if $G$ has no
induced $P_5$, then the far sets agree along every edge of $J_{b,c}$, and therefore on every connected
component. Conversely, an induced $P_5$ $x,a,b,c,d$ gives the edge $\{a,d\}$ of $J_{b,c}$, and $x$ lies in
the far set of $a$ but not in that of $d$.
\end{proof}

Given this lemma, we are ready to prove Theorem~\ref{thm:p5}.

\begin{proof}[Proof of Theorem~\ref{thm:p5}]
Every vertex sends its list of neighbors to its neighbors, in $O(\Delta)$ rounds. Consider an edge
$\{b,c\}$. The vertex $b$ knows $N(b)$, $N(c)$ and the lists of all its neighbors, so it can compute
$J_{b,c}$ and the far set of every vertex of $A$; similarly, $c$ computes the far set of every vertex
of $D$. The vertex $b$ rejects if two vertices of $A$ in the same component of $J_{b,c}$ have different
far sets, and $c$ does the same for $D$. For every component $K$ of $J_{b,c}$ with at least one edge,
let $a_K$ and $d_K$ be the vertices of $K$ with the smallest identifiers in $A$ and in $D$. The vertex
$b$ sends the pair $(c,d_K)$ to every $a\in A\cap K$, and $a$ checks that its far set is contained in
that of $d_K$: for every $x\in N(a)$, it knows $N(x)$, so it can test whether $x\in X$, that is,
whether $x\notin\{b,c\}$ and $b,c\notin N(x)$, and whether $d_K\in N(x)$. Symmetrically, $c$ sends
$(b,a_K)$ to every $d\in D\cap K$, and $d$ checks that its far set is contained in that of $a_K$. A
vertex rejects if one of its checks fails.

If $G$ has no induced $P_5$, then no check fails, by Lemma~\ref{lem:farsets}. If no check fails, then
in every component $K$, the vertices of $A\cap K$ have a common far set, the vertices of $D\cap K$
have a common far set, and each of the two sets is contained in the other, so all far sets in $K$ are
equal, and $G$ has no induced $P_5$ by Lemma~\ref{lem:farsets}. Finally, the vertex $b$ sends at most
one pair over the edge $\{a,b\}$ for every neighbor $c$ of $b$, so every edge carries at most $\Delta$
pairs in each direction, and the algorithm takes $O(\Delta)$ rounds.
\end{proof}

\section{Short induced cycles}\label{sec:counting}

In this section we prove Theorem~\ref{thm:c5}, assuming
Theorem~\ref{thm:qh} for
$C_7$.

\subsection{Our Counting Framework}

\paragraph{Color Coding. } We begin by counting non-induced cycles. The counts are computed by passing numbers along the edges. To count $k$-cycles, every vertex $s$ starts a count, and in every step, every vertex adds up the counts per starting vertex $s$ that its neighbors held in the previous step. After $k-1$ steps, every neighbor $v$ of $s$ holds the number of walks on $k$ vertices from $s$ to $v$, and each of these walks that is a path closes a $k$-cycle, not
necessarily induced, with the edge $\{v,s\}$. However, a count remembers only the first vertex $s$ of the
walk, so it cannot exclude walks that visit a vertex twice. Color coding~\cite{AYZ95,EFF17,CE26} solves
this problem. Every vertex picks a random color in $[k]$, which is its position on the
cycle, the counts start only at vertices of color $1$, and in step $i$, only the vertices of color
$i+1$ extend counts, from their neighbors of color $i$. The vertices of a counted walk then have
distinct colors, so the walk is a path. The price is that a cycle is counted only if it is colorful,
which happens with probability $\Omega(1)$ as we shall claim. For this claim, we add the color $\bot$ which removes the vertex from the graph.

\paragraph{Non-Induced Yields Induced. } The above counting procedure works only for non-induced cycle counting, but may also count cycles with chords since the explicit vertices of each path are omitted, and only their number traverses the network, and hence one cannot trivially verify these chords do not exist. We solve this by two techniques. 

Recall that for a graph $F$ and a pattern graph $H$ on $[k]$,
$s_H(F)$ is the number of \emph{non-induced} copies of $H$ in $F$. A simple inclusion-exclusion argument
shows that, for every coloring,

\begin{equation} \label{eq:in-ex}
\nind H=\sum_{F}(-1)^{|E(F)|-|E(H)|}\,s_H(F)\,\#F,
\end{equation}

where $F$ ranges over the graphs on $[k]$ up to isomorphism, $\#F$ is the number of
colorful non-induced copies of $F$, and $\nind H$ is the number of colorful induced copies
of $H$. Censor-Hillel and Ewaied~\cite{CE26}
use Equation~\eqref{eq:in-ex} to detect induced paths, and call the terms with $F\neq H$ \emph{local
corrections}. We follow this direction as well. Our main technical contribution is the computation
of such corrections, by a new technique for collecting information (see Section~\ref{sec:qh}).

\paragraph{Modular Counting. } In some cases, computing local corrections can be costly. For example,
counting copies of $C_4$ in~\cite{CE26} requires more than $O(1)$ rounds, and hence the counting is done modulo
some prime $p$, which cancels $s_H(F)$ for graphs $F$ that are hard to count with $p\mid s_H(F)$. This could lead to false negatives, since $\nind H$ can be divisible by $p$. A random coloring, however, prevents this cancellation with a constant probability.
\begin{lemma}[Generalization of Lemma~2.5 of~\cite{CE26}]\label{lem:noncancel}
If $G$ contains an induced copy of $H$ and the vertices are colored independently and uniformly from $[k]\cup\{\bot\}$, then for every prime $p$, $\Pr[\nind H\not\equiv0\pmod p]\ge(k+1)^{-k}$.
\end{lemma}
Lemma~2.5 of~\cite{CE26} is stated for induced copies of $P_k$ and for counting modulo $2$, but its
proof uses neither: it applies verbatim to the induced copies of any graph $H$ on $[k]$ and to
counting modulo any prime $p$.

We can therefore turn suitable modular counters into an induced-subgraph detector.

\begin{lemma}\label{lem:rule}
Let $p$ be a fixed prime, let $H$ be a graph on $[k]$, and let $\mathcal{F}$ be a set of graphs on
$[k]$ such that, for a given coloring, the vertices can compute in $T(n)$ rounds, for every
$F\in\mathcal F$, values whose sum is $\#F$ modulo $p$. If every graph $F\notin\mathcal F$ on $[k]$ satisfies
$s_H(F)\equiv0\pmod p$, then induced-$H$ detection can be solved
with one-sided error in $\tilde O(T(n))$ rounds, with failure probability at most $1/n^c$, for every
constant $c$.
\end{lemma}

The remaining issue is to aggregate these local counts, for which we use the following
diameter reduction.

\begin{theorem}[Theorem~15 of~\cite{EFF22}]\label{thm:diameter-reduction}
Let $F$ be a fixed connected graph on $k$ vertices, and suppose that a randomized \congest{}
algorithm detects $F$ on $n$-vertex networks of diameter at most $D$ in $T(n,D)$ rounds, with error
probability $\rho=o(1/(n\log n))$. Then there is a randomized \congest{} algorithm that detects $F$
on arbitrary $n$-vertex networks in
\[
  \tilde O\bigl(T(n,O(k\log n))+k\log^2 n\bigr)
\]
rounds, with error probability at most $O(\rho n\log n)+1/\operatorname{poly}(n)$.
\end{theorem}

Thus, since $k$ is fixed, it suffices to design the algorithm for diameter $D=O(\log n)$.

Using Lemma~\ref{lem:noncancel} and this reduction, we now prove Lemma~\ref{lem:rule}.

\begin{proof}[Proof of Lemma~\ref{lem:rule}]
By Theorem~\ref{thm:diameter-reduction}, we assume that the diameter $D$ of $G$ is $O(\log n)$.
Every vertex chooses $O(\log n)$ independent, uniformly random colors in
$[k]\cup\{\bot\}$, one for each of $O(\log n)$ colorings. For each coloring, the vertices compute $\#F$
modulo $p$ for every graph $F$ with $s_H(F)\not\equiv0\pmod p$, and the root aggregates the counts over
a breadth-first search tree of depth $D$. The root rejects if, for some coloring, the right side
of Equation~\eqref{eq:in-ex} is nonzero modulo $p$, and accepts otherwise.

The graphs $F$ with $s_H(F)\equiv0\pmod p$ vanish from Equation~\eqref{eq:in-ex} modulo $p$, so for each
coloring, the root obtains $\nind H$ modulo $p$. If $G$ has no induced copy, then $\nind H=0$ for every
coloring, and the root never rejects. Otherwise, by Lemma~\ref{lem:noncancel}, each coloring
independently makes the root reject with probability at least $(k+1)^{-k}$, so the probability that the
root accepts is at most $1/n^{c+2}$ if the hidden constant is sufficiently large.

For each of the at most $2^{\binom k2}=O(1)$ graphs $F$, the counting takes $O(T(n) \log n)$ rounds for all the
colorings. A count modulo $p$ has $O(1)$ bits, so one message of $O(\log n)$ bits carries the
counts, and the aggregation takes $O(D)$ rounds. Hence the algorithm for diameter
$D=O(\log n)$ takes $O(T(n)\log n+\log n)$ rounds, and Theorem~\ref{thm:diameter-reduction} gives the claimed
$\tilde O(T(n))$ bound with failure probability at most $1/n^c$.
\end{proof}

\begin{remark}
  If $T(n) = \Omega(n)$, we can give up the diameter reduction and apply the aggregation over any BFS tree in $O(n)$ rounds, and if the counting procedures require only $O(1)$ bit for each edge in each round, we can compress $\log n$ trials into $O(T(n))$ rounds by sending, in every round, a vector containing the $O(1)$ bits of each trial in $O(1)$ \congest{} messages.
\end{remark}

\subsection{Three local counters}

With the framework in place, it remains to build local counters for the relevant graphs
$F$.

\begin{lemma}\label{lem:counters}
For a vertex $v$ of $F$, let $N_F[v]$ denote its closed neighborhood. If a graph $F$ on $[k]$
satisfies one of the following conditions,
\begin{enumerate}[label=(\Alph*), leftmargin=2.2em]
  \item There is a vertex $r$ of $F$ such that every edge of $F$ has an endpoint in $N_F[r]$.
  \item There are an edge $\{a,b\}$ of $F$, a vertex $s\notin\{a,b\}$, and a partition of the other $k-3$
    vertices into sets $L$ and $R$, such that no edge of $F$ joins $L$ and $R$, every edge of $F$ with
    both endpoints in $\{a,b,s\}\cup L$ has an endpoint in $N_F[a]$, and every edge of $F$ with both
    endpoints in $\{a,b,s\}\cup R$ has an endpoint in $N_F[b]$.
  \item There is a vertex $s$ of $F$ such that deleting $s$ from $F$ leaves a forest.
\end{enumerate}
then $\#F$, exactly or modulo a prime, can be computed at one vertex, the root, in $O(n)$ rounds for a given coloring.
\end{lemma}

\begin{proof}
We first reduce the computation of $\#F$ to counting well-colored copies. For a permutation
$\pi$ of $[k]$, let $\pi\circ c$ be the coloring that gives every vertex $v$ with
$c(v)\neq\bot$ the color $\pi(c(v))$ and keeps the color $\bot$, and let $N_\pi$ be the number
of well-colored non-induced copies of $F$ under $\pi\circ c$. Let $X$ be a colorful set. Every
bijection from $X$ to $[k]$ is the restriction of $\pi\circ c$ to $X$ for exactly one permutation
$\pi$, and $X$ is the vertex set of a well-colored non-induced copy of $F$ under $\pi\circ c$ exactly when this
restriction is an isomorphism from $(X,A)$ to $F$ for some edge set $A\subseteq E(G[X])$; this edge
set is then the preimage of $E(F)$. Every copy $(X,A)$ counted in $\#F$ admits exactly
$|\mathrm{Aut}(F)|$ isomorphisms from $(X,A)$ to $F$, so
\[
  \sum_{\pi}N_\pi=|\mathrm{Aut}(F)|\cdot\#F,
\]
where $\pi$ ranges over the $k!$ permutations of $[k]$.

The vertices compute the numbers $N_\pi$ one permutation after another, which multiplies the
number of rounds by $k!=O(1)$, and the root adds them up. To compute $\#F$ exactly, the vertices
compute every $N_\pi$ exactly, and the root divides the sum by $|\mathrm{Aut}(F)|$. To compute
$\#F$ modulo a prime $p$, they compute every $N_\pi$ modulo $M=p\cdot|\mathrm{Aut}(F)|$, so every
count still has $O(1)$ bits. The sum modulo $M$ is then $|\mathrm{Aut}(F)|$ times the residue of
$\#F$ modulo $p$, and the root obtains $\#F$ modulo $p$ by dividing it by $|\mathrm{Aut}(F)|$.
It remains to compute $N_\pi$ for a fixed $\pi$, that is, to count the well-colored
non-induced copies of $F$ under an arbitrary coloring.

In all cases, vertices begin by sending their color to all neighbors, and then sending the list of their neighbors and their colors to all neighbors in $O(n)$ rounds. Now, we handle each case separately. 

(A) Every vertex $v\in V$ of color $r$ enumerates all choices of one vertex of each color in which
$v$ has role $r$. It adds $1$ whenever every required edge of $F$ is present. It does not check the
non-edges of $F$, so additional edges between the selected vertices are allowed. Thus, every
well-colored non-induced copy of $F$ is counted exactly once, by its vertex of color $r$. The root
adds up these counts and obtains the number of well-colored non-induced copies of $F$,
without changing the round complexity.

(B) Let $F_L$ and $F_R$ be the subgraphs of $F$ induced by $S_L=\{a,b,s\}\cup L$ and
$S_R=\{a,b,s\}\cup R$. Since no edge of $F$ joins $L$ and $R$, a well-colored selection is a
non-induced copy of $F$ exactly when its parts on $S_L$ and $S_R$ are well-colored non-induced
copies of $F_L$ and $F_R$. The two parts share only the vertices of colors $a$, $b$ and $s$, and the
first two are adjacent. The vertices go over all vertices $z\in V$ one at a time. If $z$ is
not colored $s$, they continue to the next vertex. Otherwise, for every pair $u,v$ colored $a,b$
respectively, the lists received by $u$ suffice to check every edge of $F_L$, and the lists received
by $v$ suffice to check every edge of $F_R$. The vertex $u$ counts the copies of $F_L$ through $u$,
$v$ and $z$, and $v$ counts those of $F_R$. The vertex $u$ sends its count to $v$ in one round, and
$v$ adds the product of the two counts to its count. Every $z$ takes the same $O(1)$ rounds,
whether or not it is colored $s$, so the schedule does not depend on the coloring, and the vertices
finish after $O(n)$ rounds.

(C) The vertices go over all vertices $z\in V$ one at a time. If $z$ is not colored $s$, they
continue to the next vertex. Otherwise, as in the tree detection of~\cite{EFF17}, root every tree of $F-s$; from the
leaves upward, every vertex $v$ of color $i$ sends to its neighbors the number of copies of the
subtree of $i$ in which $v$ is the vertex of color $i$. This number is $0$ if $\{i,s\}\in E(F)$ and
$\{v,z\}\notin E$, and otherwise it is the product, over the children $j$ of $i$, of the sum of the
numbers that $v$ received from its neighbors of color $j$. This takes $O(1)$ rounds per $z$,
and the vertices spend the same number of rounds on a vertex $z$ that is not colored $s$, so the
schedule does not depend on the coloring. The
number of copies in which $z$ is the vertex of color $s$ is the product, over the trees of $F-s$, of the sums of the numbers of
the vertices whose color is the root of the tree. The root of the network learns all these sums,
$O(n)$ numbers in total, in $O(n)$ rounds by standard pipelining over a breadth-first search tree,
and adds up the numbers of copies over all $z$. The recurrence checks only the required
edges and allows any additional edges, so the result is the number of well-colored
non-induced copies of $F$.
\end{proof}

We note that for $F=C_k$, case (C) is the counting procedure we discussed earlier.

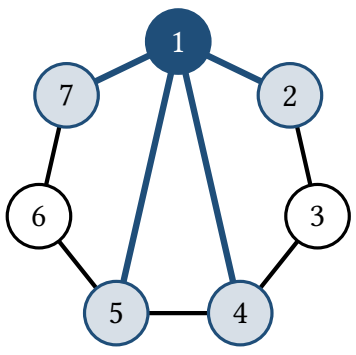
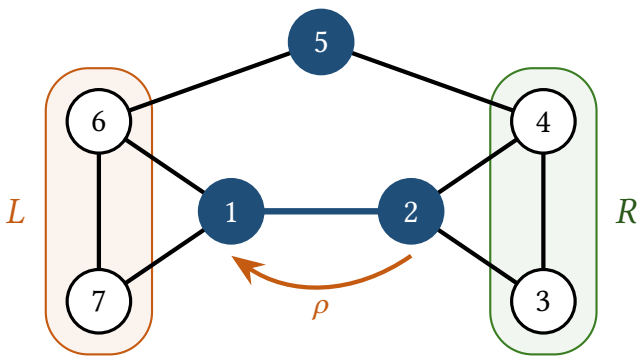
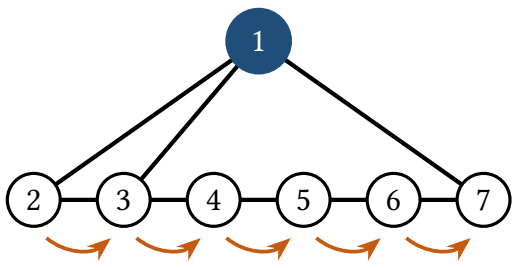
\begin{figure}[t]
\centering
\begin{subfigure}[b]{0.21\textwidth}
\centering
\begin{tikzpicture}[scale=0.7, every node/.style={transform shape}]
  \foreach \k in {1,...,7} \coordinate (a\k) at ({90-360*(\k-1)/7}:1.35cm);
  \foreach \i/\j in {2/3,3/4,4/5,5/6,6/7} \draw[he] (a\i) -- (a\j);
  \foreach \j in {2,4,5,7} \draw[heme] (a1) -- (a\j);
  \node[hvme] at (a1) {1};
  \foreach \k in {2,4,5,7} \node[hvin] at (a\k) {\k};
  \foreach \k in {3,6} \node[hv] at (a\k) {\k};
\end{tikzpicture}
\caption{(A), $r=1$.}
\label{fig:typeA}
\end{subfigure}\hfill
\begin{subfigure}[b]{0.32\textwidth}
\centering
\begin{tikzpicture}[scale=0.7, every node/.style={transform shape}]
  \coordinate (b5) at (0,1.6);
  \coordinate (b1) at (-0.85,0);
  \coordinate (b2) at (0.85,0);
  \coordinate (b6) at (-2.1,0.85);
  \coordinate (b7) at (-2.1,-0.85);
  \coordinate (b4) at (2.1,0.85);
  \coordinate (b3) at (2.1,-0.85);
  \begin{scope}[on background layer]
    \node[fit=(b6)(b7), draw=corange, rounded corners=8pt, fill=corange!7,
      inner sep=10pt] (Lbox) {};
    \node[fit=(b4)(b3), draw=cgreen, rounded corners=8pt, fill=cgreen!7,
      inner sep=10pt] (Rbox) {};
  \end{scope}
  \node[text=corange, left=0.5mm of Lbox] {$L$};
  \node[text=cgreen!70!black, right=0.5mm of Rbox] {$R$};
  \foreach \i/\j in {5/6,6/7,7/1,1/6,5/4,4/3,3/2,2/4} \draw[he] (b\i) -- (b\j);
  \draw[heme] (b1) -- (b2);
  \draw[harr, corange] ($(b2)+(0,-0.42)$) to[bend left=35]
    node[below, font=\footnotesize]{$\rho$} ($(b1)+(0,-0.42)$);
  \foreach \k in {5,1,2} \node[hvme] at (b\k) {\k};
  \foreach \k in {6,7,4,3} \node[hv] at (b\k) {\k};
\end{tikzpicture}
\caption{(B), $s=5$.}
\label{fig:typeB}
\end{subfigure}\hfill
\begin{subfigure}[b]{0.27\textwidth}
\centering
\begin{tikzpicture}[scale=0.7, every node/.style={transform shape}]
  \foreach \k in {2,...,7} \coordinate (c\k) at ({0.85*(\k-2)},0);
  \coordinate (cz) at ({0.85*2.5},1.5);
  \draw[he] (c2) -- (c3) -- (c4) -- (c5) -- (c6) -- (c7);
  \foreach \k in {2,3,7} \draw[he] (cz) -- (c\k);
  \foreach \k in {3,...,7} {
    \pgfmathtruncatemacro{\m}{\k-1}
    \draw[-{Stealth[length=1.6mm]}, corange, line width=0.7pt]
      ($(c\m)+(0.12,-0.36)$) to[bend right=40] ($(c\k)+(-0.12,-0.36)$);
  }
  \node[hvme] at (cz) {1};
  \foreach \k in {2,...,7} \node[hv, minimum size=5mm] at (c\k) {\k};
\end{tikzpicture}
\caption{(C), $s=1$.}
\label{fig:typeC}
\end{subfigure}
\caption{The three subgraph classes of Lemma~\ref{lem:counters}.}
\Description{Three seven-vertex graphs illustrating the conditions (A), (B) and (C) of the
counters.}
\label{fig:types}
\end{figure}

\subsection{Cycles on five, six and seven vertices}\label{sec:cycles}

Let $H=C_k$ with $k\in\{5,6,7\}$. By Lemma~\ref{lem:rule}, it suffices to count the copies of every
graph $F$ on $[k]$ with $s_H(F)\not\equiv0\pmod p$, for a suitable prime $p$. It therefore
suffices to classify the graphs that consist of the cycle $1,2,\dots,k$ and a set of chords. A short
program enumerates all sets of chords and tests the three conditions of Lemma~\ref{lem:counters}
directly (Table~\ref{tab:classification}); the full SageMath script appears in
Appendix~\ref{app:sage}. For $k=5$, every graph satisfies one of the three
conditions of Lemma~\ref{lem:counters}. For $k=6$, the only graphs that fail all three conditions are triangular prisms, that is, two triangles joined by a perfect matching. A prism has three Hamiltonian cycles, since a Hamiltonian
cycle uses exactly two of the three matching edges, and each choice of two of them gives exactly one
Hamiltonian cycle. Thus, for a prism, $s_H(F)=3\equiv0\pmod3$. For $k=7$, the graphs with
$s_H(F)\equiv0\pmod2$ vanish, and the only remaining graphs that fail all three conditions are copies
of $\overline{C_7}$. Hence, given Theorem~\ref{thm:qh}, we are ready to prove Theorem~\ref{thm:c5}.

\begin{table}[t]
\centering
\begin{tabular}{@{}lrrr@{}}
\toprule
First condition that holds & $k=5$ & $k=6$ & $k=7$\\
\midrule
$s_H(F)\equiv0\pmod3$ (the prisms) & -- & $3$ & --\\
$s_H(F)\equiv0\pmod2$ & -- & -- & $11{,}992$\\
(A) & $31$ & $493$ & $4{,}011$\\
(B) & $1$ & $15$ & $350$\\
(C) & -- & $1$ & $8$\\
none: $\overline{C_7}$ & -- & -- & $23$\\
\bottomrule
\end{tabular}
\caption{Classification of the chorded cycles used in the proof of Theorem~\ref{thm:c5}.}
\label{tab:classification}
\end{table}

\begin{proof}[Proof of Theorem~\ref{thm:c5}]
For $C_5$, every graph $F$ with $s_H(F)>0$ satisfies a condition of Lemma~\ref{lem:counters}, so Lemma~\ref{lem:rule} applies with any fixed prime $p$ and $T=O(n)$.
For $C_6$, take $p=3$: the prisms satisfy $s_H(F)\equiv0\pmod3$, and every graph $F$ with
$s_H(F)\not\equiv0\pmod3$ satisfies a condition of Lemma~\ref{lem:counters}, so
Lemma~\ref{lem:rule} applies with $T=O(n)$. Since $n$
dominates the diameter $D\le n$, direct aggregation, without the diameter reduction, gives $O(n)$
rounds in both cases.

For $C_7$, take $p=2$. Every graph $F$ with $s_H(F)\not\equiv0\pmod2$ satisfies a condition of
Lemma~\ref{lem:counters} or is $\overline{C_7}$, and hence is countable by
Lemma~\ref{lem:counters} or
Theorem~\ref{thm:qh} in $O(n)$ or $O(n\log n)$ rounds, respectively. Hence Lemma~\ref{lem:rule} applies with
$T=O(n\log n)$, and direct aggregation gives $O(n\log n)$ rounds.
\end{proof}

\paragraph{Derandomizing $C_5$ and $C_6$. } For $C_5$, the counting is not done modularly, and hence it suffices to have at least one colorful induced $C_5$ to detect it. This is unlike the parity test for induced $P_4$, for which any fixed family that works on every graph has size $\Omega(n)$ by Lemma~\ref{lem:hash}. Following the derandomization technique of~\cite{NSS95} for color coding, we can derandomize the induced $C_5$ detection algorithm by iterating over colorings from a perfect hash family of size $O(\log n)$. These ensure that if a copy of an induced $C_5$ exists, then at least one coloring makes it colorful, and thus it is detected by our algorithm. This adds a factor of $O(\log n)$ to the running time and proves the deterministic part of Theorem~\ref{thm:c5}. We also note that the triangular prism is $\overline{C_6}$, and hence it is countable by Theorem~\ref{thm:qh} in $O(n\log n)$ rounds. Hence, for $C_6$, we can give up the modular counting and iterate over a perfect hash family, which detects an induced $C_6$ deterministically in $O(n\log^2 n)$ rounds.

\section{Counting copies of \texorpdfstring{$\overline{C_h}$}{Cbar\_h}}\label{sec:qh}

Fix $h\ge5$. In this section, we complement the proof of Theorem~\ref{thm:c5} by proving the
following result.

\noindent\textbf{Theorem~\ref{thm:qh}.}
\emph{For every fixed $h\ge5$, there exists a deterministic algorithm that can list, count, or detect
(induced or non-induced) copies of $\overline{C_h}$ in $O(n\log n)$ rounds in \congest{}.}

For that, we first route the needed edge identifiers through the network, and then assign an owner for each copy of $\overline{C_h}$, which then counts it or lists it. The counts are then aggregated over a BFS tree in $O(n)$ rounds.

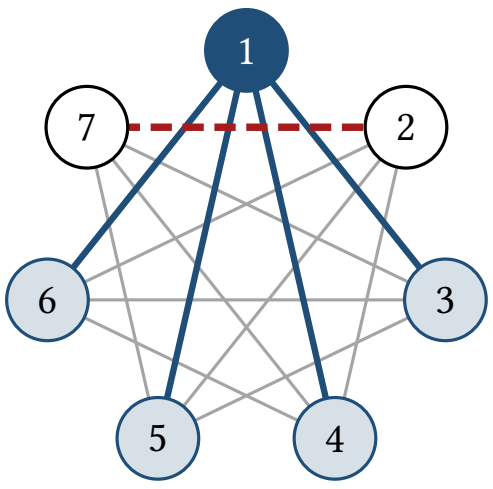
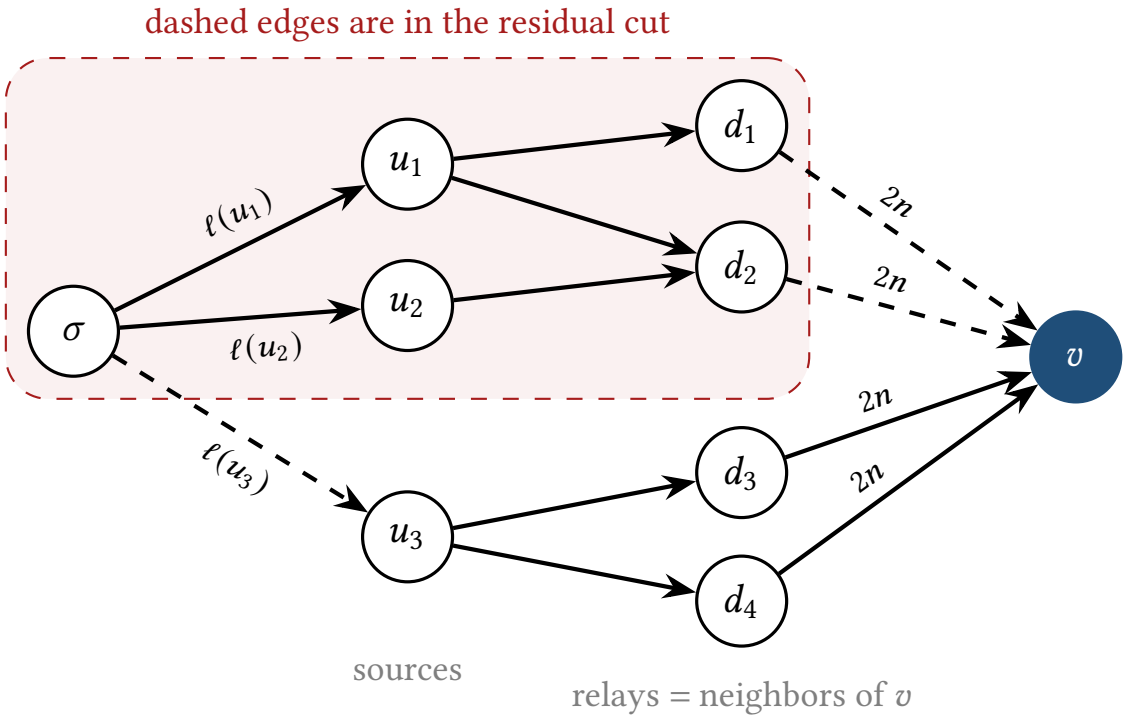
\begin{figure}[t]
\centering
\begin{subfigure}[b]{0.33\textwidth}
\centering
\begin{tikzpicture}[scale=0.9, every node/.style={transform shape}]
  \foreach \k in {1,...,7} \coordinate (p\k) at ({90-360*(\k-1)/7}:1.5cm);
  \foreach \i/\j in {2/4,2/5,2/6,3/5,3/6,3/7,4/6,4/7,5/7} \draw[heg] (p\i) -- (p\j);
  \foreach \j in {3,4,5,6} \draw[heme] (p1) -- (p\j);
  \draw[hhid] (p7) -- (p2);
  \node[hvme] at (p1) {1};
  \foreach \k in {3,4,5,6} \node[hvin] at (p\k) {\k};
  \foreach \k in {2,7} \node[hv] at (p\k) {\k};
\end{tikzpicture}
\caption{The hidden pair at the vertex of color $1$.}
\label{fig:hidden}
\end{subfigure}\hfill
\begin{subfigure}[b]{0.64\textwidth}
\centering
\begin{tikzpicture}[scale=0.85, every node/.style={transform shape}]
  \tikzset{fv/.style={hv, minimum size=7mm}}
  \node[fv] (s) at (0,0.2) {$\sigma$};
  \node[fv] (u1) at (2.6,1.5) {$u_1$};
  \node[fv] (u2) at (2.6,0.4) {$u_2$};
  \node[fv] (u3) at (2.6,-1.4) {$u_3$};
  \node[fv] (d1) at (5.2,1.8) {$d_1$};
  \node[fv] (d2) at (5.2,0.7) {$d_2$};
  \node[fv] (d3) at (5.2,-0.9) {$d_3$};
  \node[fv] (d4) at (5.2,-1.9) {$d_4$};
  \node[hvme, minimum size=7mm] (v) at (7.8,0) {$v$};
  \begin{scope}[on background layer]
    \node[fit=(s)(u1)(u2)(d1)(d2), draw=cred, dashed, rounded corners=8pt, fill=cred!6,
      inner sep=4pt] (cut) {};
  \end{scope}
  \node[font=\footnotesize, text=cred, anchor=south] at (cut.north)
    {dashed edges are in the residual cut};
  \draw[harr] (s) -- node[pos=0.55, sloped, above, font=\scriptsize]{$\ell(u_1)$} (u1);
  \draw[harr] (s) -- node[pos=0.6, sloped, below, font=\scriptsize]{$\ell(u_2)$} (u2);
  \draw[harr, dashed] (s) -- node[pos=0.55, sloped, below, font=\scriptsize]{$\ell(u_3)$} (u3);
  \foreach \pa/\pb in {u1/d1,u1/d2,u2/d2,u3/d3,u3/d4} \draw[harr] (\pa) -- (\pb);
  \foreach \pb in {d1,d2}
    \draw[harr, dashed] (\pb) -- node[pos=0.4, sloped, above, font=\scriptsize]{$2n$} (v);
  \foreach \pb in {d3,d4}
    \draw[harr] (\pb) -- node[pos=0.4, sloped, above, font=\scriptsize]{$2n$} (v);
  \node[font=\footnotesize, text=cgray] at (2.6,-2.45) {sources};
  \node[font=\footnotesize, text=cgray] at (5.2,-2.65) {relays $=$ neighbors of $v$};
\end{tikzpicture}
\caption{One stage at a receiver $v$ (Lemma~\ref{lem:transfer}).}
\label{fig:flow}
\end{subfigure}
\caption{(a)~The hidden pair in $\overline{C_7}$. (b)~The flow network and a failed minimum cut.}
\Description{The hidden pair between vertices $2$ and $7$, and the flow network at a receiver.}
\label{fig:qh}
\end{figure}

\subsection{Routing Edge Identifiers}\label{sec:transfer}

The algorithm runs in stages. At the beginning of stage $j$, every vertex $u$ has a list of neighbors $P_j(u)$, where $P_1(u)=N(u)$, and we write
$\ell_j(u)=|P_j(u)|$. Each vertex $u$ first sends $P_j(u)$ to all its neighbors, and each vertex
then sends $\ell_j(u)$ to all neighbors for each neighbor $u$. Let
\[
A(v)=\{u\in V\setminus N[v]\mid N(u)\cap N(v)\ne\emptyset\}
\]
be the set of senders for $v$. Their lists are routed through the common neighbors $N(v)\cap N(u)$.

To choose how many edge identifiers each sender gets to send to $v$ at each stage, $v$ builds a
maximum-flow network as follows. A new source vertex $\sigma$ is connected to each $u\in A(v)$
with capacity $\ell_j(u)$. Each $u$ is connected to every $d\in N(v)\cap N(u)$ with capacity
$D_j(v)+1$, where $D_j(v)=\sum_{u\in A(v)}\ell_j(u)$ is the total size of all lists that need to
be routed, and every $d$ is connected to $v$ with an edge of capacity $2n$ (see
Figure~\ref{fig:flow}). The vertex $v$ locally computes a maximum flow $f_v$. Let $F_j(v)$ be the set
of vertices in $A(v)$ that are reachable from $\sigma$ in the
residual graph of $f_v$.
The vertex $v$ sends to each neighbor $d$, for each vertex $u\in A(v)\setminus F_j(v)$, the pair
$(f_v(\{u,d\}),\alpha_v(u,d))$, where
\[
\alpha_v(u,d)=\sum_{\substack{d'\in N(v)\cap N(u)\\ \mathrm{ID}(d')<\mathrm{ID}(d)}}f_v(\{u,d'\}).
\]
Each vertex $d\in N(v)\cap N(u)$ then sorts the edges in $P_j(u)=\{\{u,x_i\}\}_{i=1}^{\ell_j(u)}$ by
$\mathrm{ID}(x_i)$ and sends $\{u,x_i\}$ for every $\alpha_v(u,d)<i\le\alpha_v(u,d)+f_v(\{u,d\})$ to
$v$. Notice that some vertices $u\in F_j(v)$ might have a nonzero flow from $\sigma$ but we do not route their lists to $v$.

Let $B_j(v)$ be the shared neighbors of $F_j(v)$ and $v$. We set the list sent by $v$ to all
neighbors in the next stage to $P_{j+1}(v)=B_j(v)$. The algorithm halts after $O(\log n)$ stages.
This completes the description of our routing algorithm. We begin by proving it correctly routes
every required edge to detect a copy of $\overline{C_h}$, starting with the following lemma.
\begin{lemma}\label{lem:fulllist}
Every $u\in A(v)\setminus F_j(v)$ sends its full list to $v$ by the end of the stage.
\end{lemma}

\begin{proof}
Fix a vertex $u\in A(v)\setminus F_j(v)$. By definition, the sets of sent edges from each vertex
$d\in N(u)\cap N(v)$ are disjoint, and each one sends $f_v(\{u,d\})$. Since the edge $\{\sigma,u\}$
is saturated, $v$ receives $\sum_{d\in N(u)\cap N(v)}f_v(\{u,d\})=\ell_j(u)$ distinct edge
identifiers.
\end{proof}

For a vertex $v$ of a copy of $\overline{C_h}$, the two
vertices of the copy that are not adjacent to $v$ in $\overline{C_h}$ are its \emph{cycle neighbors}.
If $a$ and $b$ are the cycle neighbors of $v$, then $\{a,b\}$ is the only edge that $v$ cannot check
from its two-hop neighborhood (see Figure~\ref{fig:hidden}). A copy is resolved once one vertex $v$
receives the list of one of its cycle neighbors.

The key invariant is that edges of an unresolved copy are never removed from the lists
$P_j(u)$.
\begin{lemma}\label{lem:unresolved}
At the beginning of every stage, every vertex $v$ of every unresolved copy keeps all its
$\overline{C_h}$-neighbors in that copy in its list $P_j(v)$. After the stage, the copy is either
resolved, or
this remains true for the next lists.
\end{lemma}

\begin{proof}
We prove by induction. The base is trivial because $P_1(u)=N(u)$. Consider an unresolved copy and a vertex $v$ in
it. Let $a$ and $b$ be the two cycle neighbors of $v$. The vertices $a$ and $b$ are adjacent in
$\overline{C_h}$, so $b\in P_j(a)$ and $a\in P_j(b)$. If $v$ receives $P_j(a)$ or $P_j(b)$, then the
copy is resolved. Otherwise, we know that $a,b\in F_j(v)$ given $h\ge5$. Every
$\overline{C_h}$-neighbor of $v$ in the copy is adjacent in $\overline{C_h}$ to at least one of $a$
and $b$. It therefore belongs to $N(v)\cap N(a)$ or to $N(v)\cap N(b)$, and hence to
$B_j(v)=P_{j+1}(v)$.
\end{proof}

It therefore only remains to prove that all lists are empty after $O(\log n)$ stages.
We first relate the unresolved lists to the value of the minimum cut.
\begin{lemma}\label{lem:transfer}
If $F_j(v)\ne\emptyset$, then
\[
  2n|B_j(v)|<\sum_{u\in F_j(v)}\ell_j(u).
\]
\end{lemma}

\begin{proof}
Consider the cut that includes all edges incident to $\sigma$, and the minimum cut. The value of the
former is $D_j(v)=\sum_{u\in A(v)}\ell_j(u)$, and the value of the latter is
$\sum_{u\in A(v)\setminus F_j(v)}\ell_j(u)+2n|B_j(v)|$, since edges from $A(v)$ to
$N(v)$ have capacity $D_j(v)+1$ and hence are not in the minimum cut
(see Figure~\ref{fig:flow}). Since $F_j(v)\ne\emptyset$, some edge out of $\sigma$ has residual
capacity, so the maximum flow is strictly smaller than $D_j(v)$. Therefore,
\[
  \sum_{u\in A(v)\setminus F_j(v)}\ell_j(u)+2n|B_j(v)|<D_j(v),
\]
which concludes the proof. 
\end{proof}

This cut inequality is exactly what makes the lists shrink exponentially.
\begin{lemma}\label{lem:shrink}
For every stage $j\ge1$ and every vertex $v$, $|B_j(v)|<n/2^j$. 
\end{lemma}

\begin{proof}
For $j=1$, Lemma~\ref{lem:transfer} gives
$2n|B_1(v)|<\sum_{u\in F_1(v)}|N(u)|\le n^2$, and hence $|B_1(v)|<n/2$. If the
claim holds for $j-1$, then by Lemma~\ref{lem:transfer},
\[
2n|B_j(v)|<\sum_{u\in F_j(v)}|B_{j-1}(u)|
<n\cdot\frac{n}{2^{j-1}}.
\]
Dividing by $2n$ gives $|B_j(v)|<n/2^j$.
\end{proof}

We now move to analyzing the round complexity of the algorithm, beginning with a single stage.
\begin{lemma}\label{lem:stage}
Each stage finishes in $O(n)$ rounds.
\end{lemma}

\begin{proof}
Since the lists are neighbor lists, $|P_j(u)|\le n$, and thus can be sent to all neighbors in
$O(n)$ rounds. Each pair is of size at most $2\log n$, and $v$ sends at most $n$ of them in $2n$ rounds.
Each vertex $d\in N(v)$ sends at most $\sum_{u\in A(v)}f_v(\{u,d\})\le 2n$ identifiers, by the
flow constraints, thus concluding at most $O(n)$ rounds.
\end{proof}

For $j>\log_2 n$, every $B_j(v)$ is empty, and all vertices halt after $O(n\log n)$ rounds.
Consequently, every copy is resolved by then: otherwise, by Lemma~\ref{lem:unresolved}, the
lists of its vertices would contain their $\overline{C_h}$-neighbors in the copy and would not be
empty.

\subsection{Counting}\label{sec:qh-count}

Notice that one copy can be resolved by multiple vertices of it, and hence one copy can be counted
many times. To resolve this, a vertex learns when other vertices in a copy resolved it. We hence
prove Theorem~\ref{thm:qh}.

\begin{proof}[Proof of Theorem~\ref{thm:qh}]
First, we route the lists as described above, so that every copy of $\overline{C_h}$ is resolved
by at least one vertex in $O(n\log n)$ rounds. Let $\delta(u,v)$ be the first stage $j$ such that $P_j(u)\ne\emptyset$ and $v$ has
learned $P_j(u)$, or $\infty$ if there is no such stage; $v$ stores the list it learned in that stage. The vertex $v$ knows $\delta(u,v)$ from its
flow, and it also knows $\delta(v,u)$: if $u\in N(v)$, then $\delta(v,u)=1$, and otherwise the
vertices that forward the list of $v$ to $u$ are neighbors of $v$ and tell $v$ in the same stage,
which takes $O(n)$ rounds per stage. Each vertex $v$ sends $\delta(u,v),\delta(v,u)$ to all
neighbors for every vertex $u\in V$. If $a$ and $u$ are non-adjacent vertices of a copy, then every other vertex of the copy is adjacent in the copy to $u$ or to $a$. Hence every vertex of a copy learns $\delta(a,u)$ for every vertex $u$ of the copy and every non-neighbor $a$ of $u$ in this copy. The vertex that first resolved the copy (i.e.\ with
the earliest $\delta(a,u)$ where $a$ is a cycle neighbor of $u$) counts this copy, breaking ties by
identifiers. Finally, the counts are summed over a BFS tree in $O(n)$ rounds.

Every copy is resolved by Lemma~\ref{lem:unresolved}, and exactly one vertex counts it (or lists it),
implying the correctness of the count. The vertex that counts a copy knows every pair of its
vertices: the pairs that contain itself or one of its neighbors from the lists of stage~$1$, and the
hidden pair from the list it stored, which contains this edge by Lemma~\ref{lem:unresolved}. Hence it
can also list the copy and check whether it is induced, and for detection, a vertex that lists a copy
rejects. The routing takes $O(n\log n)$ rounds, and sending the stages
$\delta$ and collecting the counts over the BFS tree take $O(n)$ rounds, concluding a total
complexity of $O(n\log n)$ rounds.
\end{proof}

\section{Discussion}\label{sec:discussion}

Theorem~\ref{thm:c5} is optimal up to logarithmic factors, by the lower bound of
Le Gall and Miyamoto~\cite{LGM21}, and so is Theorem~\ref{thm:qh}, by Theorem~\ref{thm:qh-lower}. We conclude with three open questions.
First, for $8\le k\le15$, the best lower bound for induced $C_k$ is still
$\Omega(n/\log n)$~\cite{LGM21}, while the best upper bound is $\tilde O(n^{2-2/(3k+1)})$~\cite{EFF22}.
For these cycles, the counting identity leaves more graphs than the three counters and the counter for
$\overline{C_h}$ can handle, and each such graph needs its own counter. Is there a near-linear
algorithm? Second,
our algorithms for induced cycles are randomized only through the colorings; the counters themselves
are deterministic, and for $C_5$ and $C_6$, whose counts are exact, a perfect hash family removes the
randomness. Is there a deterministic near-linear algorithm for induced $C_7$? 
Third, the counter for $\overline{C_h}$ utilizes properties satisfied by other graphs such as the complement of a disjoint union of cycles of length at least five. Can we find a characterization of such graphs that can be resolved by a similar counter?

\paragraph{Use of AI tools.} In preparing this submission, AI was used to fill in the details of the proof of Theorem~\ref{thm:qh-lower} and search for preexisting results for Theorem~\ref{thm:p4}. It was also used to classify the subgraphs as shown in Table~\ref{tab:classification}, review drafts and point out gaps and possible corrections. All proofs and claims were checked by the authors, who take full responsibility for the content of the paper.

\appendix

\section{Fixed families of colorings for local counting}\label{app:hash}

Local counting~\cite{CE26} detects induced $P_4$ as follows. Every vertex picks a random color in
$[4]\cup\{\bot\}$, and a vertex rejects if it lies on an odd number of induced $P_4$s whose vertex
sets are colorful. If $G$ contains an induced $P_4$, then some vertex rejects with constant
probability, and $O(\log n)$ independent colorings make the error probability small. One way
to make this deterministic is to fix a family of colorings in advance, before the graph is known,
and to run the test with every coloring of the family. For non-induced patterns, this works with few
colorings: a perfect hash family of $O(\log n)$ colorings makes every set of four vertices colorful
under at least one of its colorings~\cite{NSS95}. Local counting asks for more, namely an \emph{odd}
number of colorful copies through some vertex, and this requirement turns out to be much harder to
meet. We prove this in the following lemma.
\begin{lemma}\label{lem:hash}
Let $V$ be a set of $n\ge4$ vertices, and let $c_1,\dots,c_t\colon V\to[4]\cup\{\bot\}$ be colorings
such that for every graph $G$ on $V$ that contains an induced $P_4$, some vertex lies on an odd
number of induced $P_4$s of $G$ whose vertex sets are colorful under some $c_i$. Then
$t\ge(n-3)/4$.
\end{lemma}

\begin{figure}[!htb]
\centering
\begin{subfigure}[b]{0.44\textwidth}
\centering
\begin{tikzpicture}[scale=0.76, every node/.style={transform shape},
  grp/.style={rounded corners=3pt, minimum width=12mm, minimum height=6mm, inner sep=2pt,
    line width=0.6pt, font=\small, text width=10mm}]
  \node[grp, draw=corange, fill=corange!18, align=left] (A3) at (-2.35,0.85) {$A_3$};
  \node[grp, draw=cgreen, fill=cgreen!18, align=left] (A4) at (-2.35,0) {$A_4$};
  \node[grp, draw=cgray, fill=cgray!10, align=center] (XA) at (-2.35,-1.2) {$X\setminus A$};
  \node[grp, draw=corange, fill=corange!18, align=right] (B3) at (2.35,0.85) {$B_3$};
  \node[grp, draw=cgreen, fill=cgreen!18, align=right] (B4) at (2.35,0) {$B_4$};
  \node[grp, draw=cgray, fill=cgray!10, align=center] (YB) at (2.35,-1.2) {$Y\setminus B$};
  \node[hv, fill=cblue!20] (a) at (-0.7,0.42) {$a$};
  \node[hv, fill=cred!15] (b) at (0.7,0.42) {$b$};
  \coordinate (x) at ($(A3.east)+(-0.18,0)$);
  \coordinate (y) at ($(B4.west)+(0.18,0)$);
  \begin{scope}[on background layer]
    \node[fit=(A3)(A4)(XA), draw=cgray, dashed, rounded corners=5pt, inner sep=4pt,
      label={above:$X$}] (Xbox) {};
    \node[fit=(B3)(B4)(YB), draw=cgray, dashed, rounded corners=5pt, inner sep=4pt,
      label={above:$Y$}] (Ybox) {};
    \draw[cblue!30, line width=4.5pt, line cap=round, line join=round] (x) -- (a) -- (b) -- (y);
  \end{scope}
  \foreach \g in {A3,A4} \foreach \d in {-0.14,0,0.14} \draw[he] (a) -- ($(\g.east)+(0,\d)$);
  \foreach \g in {B3,B4} \foreach \d in {-0.14,0,0.14} \draw[he] (b) -- ($(\g.west)+(0,\d)$);
  \draw[heme] (a) -- (b);
  \fill (x) circle (1.4pt) node[left=0.5pt, font=\scriptsize] {$x$};
  \fill (y) circle (1.4pt) node[right=0.5pt, font=\scriptsize] {$y$};
  \draw[decorate, decoration={brace, amplitude=4pt}] ($(Xbox.west|-A4.south)+(-3pt,0)$) --
    ($(Xbox.west|-A3.north)+(-3pt,0)$) node[midway, left=4pt] {$A$};
  \draw[decorate, decoration={brace, amplitude=4pt}] ($(Ybox.east|-B3.north)+(3pt,0)$) --
    ($(Ybox.east|-B4.south)+(3pt,0)$) node[midway, right=4pt] {$B$};
\end{tikzpicture}
\caption{The graph $G$ and a coloring $c_i$.}
\label{fig:hash-graph}
\end{subfigure}\hfill
\begin{subfigure}[b]{0.54\textwidth}
\centering
\begin{tikzpicture}[scale=0.78, every node/.style={transform shape}]
  \fill[cblue!6] (0,0) rectangle (3.2,1.6);
  \fill[corange!25] (0,0.95) rectangle (3.2,1.2);
  \fill[cgreen!22] (2.15,0) rectangle (2.4,1.6);
  \fill[cblue!50] (2.15,0.95) rectangle (2.4,1.2);
  \draw[cblue, line width=0.7pt] (0,0) rectangle (3.2,1.6);
  \node[text=cblue, anchor=south west, inner sep=1pt] at (0,1.62) {$M_X$};
  \node[font=\scriptsize, anchor=east] at (-0.05,1.075) {$(i,\alpha)$};
  \draw[decorate, decoration={brace, amplitude=4pt}] (-0.85,0) -- (-0.85,1.6)
    node[midway, left=4pt, font=\small] {$\le2t$ rows};
  \foreach \xx/\lab in {0.12/x_1,2.275/x_j,3.08/x_r}
    \node[font=\scriptsize, below=1pt] at (\xx,0) {$\lab$};
  \draw[decorate, decoration={brace, amplitude=4pt, mirror}] (0,-0.42) -- (3.2,-0.42)
    node[midway, below=4pt, font=\small] {$r$ columns};
  \node[font=\scriptsize, above] (cell) at (2.275,2.2) {$[c_i(x_j)=\alpha]$};
  \draw[harr] (cell.south) -- (2.275,1.2);
  \fill[cgreen!8] (3.65,-0.35) rectangle (4.25,1.95);
  \fill[cgreen!28] (3.65,0.62) rectangle (4.25,0.98);
  \draw[cgreen, line width=0.7pt] (3.65,-0.35) rectangle (4.25,1.95);
  \node[font=\scriptsize] at (3.95,1.72) {$z_{X,1}$};
  \node[font=\scriptsize] at (3.95,1.3) {$\vdots$};
  \node[font=\scriptsize] at (3.95,0.8) {$z_{X,j}$};
  \node[font=\scriptsize] at (3.95,0.35) {$\vdots$};
  \node[font=\scriptsize] at (3.95,-0.12) {$z_{X,r}$};
  \node[font=\small, below=2pt] at (3.95,-0.35) {$z_X$};
  \node at (4.6,0.8) {$=$};
  \fill[white] (4.95,0) rectangle (5.3,1.6);
  \fill[corange!25] (4.95,0.95) rectangle (5.3,1.2);
  \draw[line width=0.7pt] (4.95,0) rectangle (5.3,1.6);
  \node[font=\small, below=2pt] at (5.125,0) {$M_Xz_X$};
  \node[font=\scriptsize, align=center, above] (sum) at (5.125,2.2)
    {$\sum_j[c_i(x_j)=\alpha]\,z_{X,j}$\\$=|A_\alpha|\bmod2$};
  \draw[harr] (sum.south) -- (5.125,1.2);
\end{tikzpicture}
\caption{The product $M_Xz_X$.}
\label{fig:hash-matrix}
\end{subfigure}
\caption{The graph and matrix used in the proof of Lemma~\ref{lem:hash}.}
\Description{The graph defining the sets $A_\alpha,B_\alpha$, and the matrix product encoding their
parities.}
\label{fig:hash}
\end{figure}
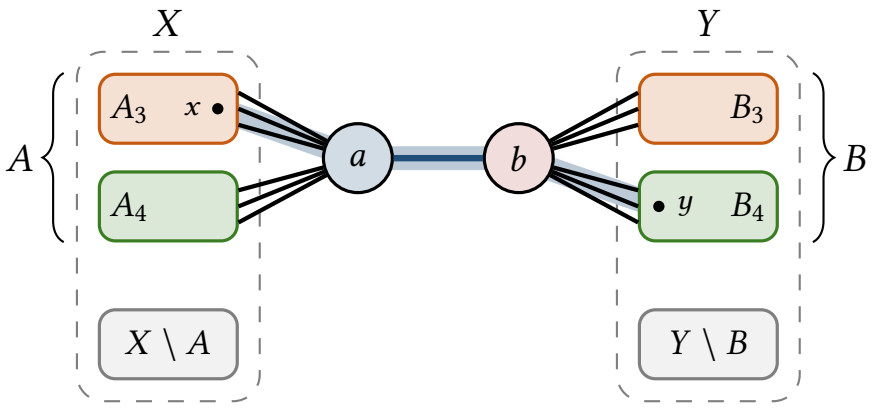
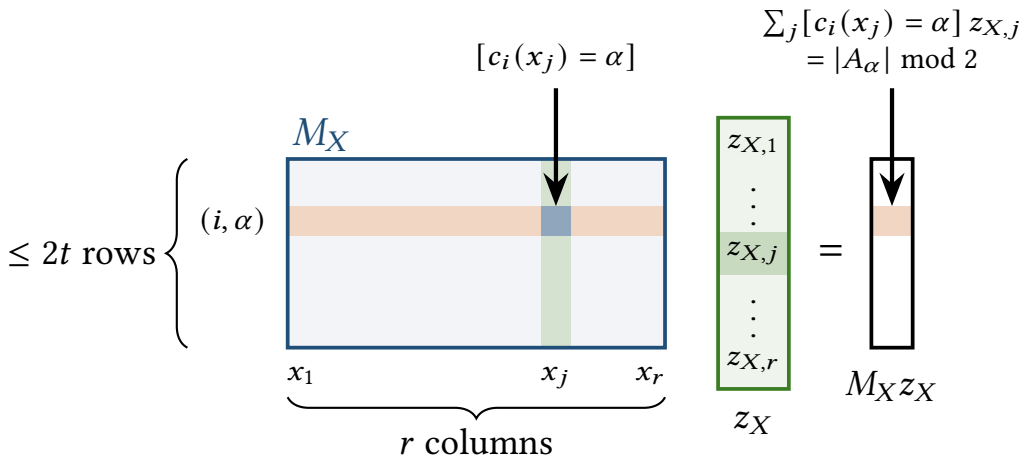

\begin{proof}
\emph{The graphs.} Fix two vertices $a,b\in V$ and disjoint sets $X=\{x_1,\dots,x_r\}$ and
$Y=\{y_1,\dots,y_r\}$ in $V\setminus\{a,b\}$, where $r=\lfloor(n-2)/2\rfloor$. For vectors
$z_X,z_Y\in\mathbb{F}_2^r$, let $G$ be the graph on $V$ whose edges are $\{a,b\}$, the edges $\{a,x_j\}$
for every $j$ with $z_{X,j}=1$, and the edges $\{b,y_j\}$ for every $j$ with $z_{Y,j}=1$; the remaining vertex,
if $n$ is odd, is isolated (Figure~\ref{fig:hash-graph}). Let $A=X\cap N(a)$ and $B=Y\cap N(b)$, so
that $z_X$ and $z_Y$ are the indicator vectors of $A$ and $B$. Since $G$ is a forest in which every
path on four vertices has $\{a,b\}$ as its middle edge, the induced $P_4$s of $G$ are exactly the paths
$x,a,b,y$ with $x\in A$ and $y\in B$. In particular, $G$ contains an induced $P_4$ whenever $z_X$ and
$z_Y$ are both nonzero.

\emph{Parities.} Consider a coloring $c_i$. If $c_i(a)=c_i(b)$, or if $c_i(a)$ or $c_i(b)$ is $\bot$,
then no induced $P_4$ of $G$ is colorful under $c_i$, so every count is zero. Otherwise, rename the
colors so that $c_i(a)=1$ and $c_i(b)=2$; this renaming depends only on $c_i$, $a$ and $b$, and not on
$z_X$ and $z_Y$. The path $x,a,b,y$ is then colorful exactly when $\{c_i(x),c_i(y)\}=\{3,4\}$. For
$\alpha\in\{3,4\}$, let $\bar\alpha$ be the other color in $\{3,4\}$, and let $A_\alpha$ and
$B_\alpha$ be the sets of vertices of color $\alpha$ in $A$ and in $B$. A vertex of $A_\alpha$ lies on
$|B_{\bar\alpha}|$ colorful induced $P_4$s, one for every possible last vertex, and similarly a
vertex of $B_\alpha$ lies on $|A_{\bar\alpha}|$ of them. The vertices $a$ and $b$ lie on all of them,
that is, on $|A_3||B_4|+|A_4||B_3|$, and every other vertex lies on none. Hence, if the four numbers
$|A_3|$, $|A_4|$, $|B_3|$ and $|B_4|$ are even, then every vertex lies on an even number of colorful
induced $P_4$s under $c_i$. It therefore suffices to find nonzero $z_X$ and $z_Y$ for which these four
numbers are even under every coloring $c_i$ with $c_i(a)\ne c_i(b)$ and $\bot\notin\{c_i(a),c_i(b)\}$.

Let $M_X$ be the matrix over $\mathbb{F}_2$ whose columns are indexed by $X$ and
whose rows are indexed by the pairs $(i,\alpha)$, where $c_i$ is a coloring with $c_i(a)\ne c_i(b)$
and $\bot\notin\{c_i(a),c_i(b)\}$, renamed as above, and $\alpha\in\{3,4\}$. The entry in row
$(i,\alpha)$ and column $x_j$ is $[c_i(x_j)=\alpha]$ (Figure~\ref{fig:hash-matrix}). The entry
$(i,\alpha)$ of $M_Xz_X$ is $\sum_j[c_i(x_j)=\alpha]\,z_{X,j}$, that is, the parity of $|A_\alpha|$ under
$c_i$. Define $M_Y$ in the same way for $Y$, so that the entries of $M_Yz_Y$ are the parities of
$|B_3|$ and $|B_4|$. Suppose that $2t<r$. Each of $M_X$ and $M_Y$ has at most $2t$ rows and $r$
columns, so it has fewer rows than columns, and there are nonzero vectors $z_X$ and $z_Y$ with
$M_Xz_X=0$ and $M_Yz_Y=0$. The resulting graph $G$ contains an induced $P_4$, but under every coloring
$c_i$, every vertex lies on an even number of colorful induced $P_4$s, which contradicts the assumption
on the family. Hence $t\ge r/2\ge(n-3)/4$.
\end{proof}

The lemma applies to every algorithm that runs the parity test of~\cite{CE26} with colorings fixed in
advance: such an algorithm needs $\Omega(n)$ colorings, whereas the randomized test needs only
$O(\log n)$ of them.

\section{Lower bounds for detecting \texorpdfstring{$\overline{C_h}$}{Cbar\_h}}\label{app:qh-lower}

To prove our lower bound, we use the standard simulation lemma.
\begin{lemma}[Simulation lemma; Theorem~9 of~\cite{LGM21}]\label{lem:simulation}
Suppose that a family of $n$-vertex graphs $G_{x,y}$ has a fixed partition $V_A\cup V_B$ and a fixed
set $E_{\mathrm{cut}}$ of edges between the two parts. If the edges inside $V_A$ depend only on $x$,
the edges inside $V_B$ depend only on $y$, and $G_{x,y}$ has a property $\mathcal P$ exactly when
$f(x,y)=1$, then every randomized \congest{} algorithm for $\mathcal P$ requires
\[
\Omega\left(\frac{\operatorname{CC}^R(f)}
{|E_{\mathrm{cut}}|\log n}\right)
\]
rounds.
\end{lemma}

We use the following communication lower bound for set disjointness, where Alice and Bob are
each given a Boolean matrix $X,Y$ of size $m\times m$, respectively, and they need to decide whether
there are no $i,j$ such that $X_{ij}=Y_{ij}=1$.
\begin{lemma}[\cite{KS92,Raz92}]\label{lem:set-intersection}
Randomized set disjointness on two $m\times m$ Boolean matrices requires
$\Omega(m^2)$ bits of communication.
\end{lemma}

Given this lemma, we reduce $\overline{C_h}$-freeness to set disjointness.

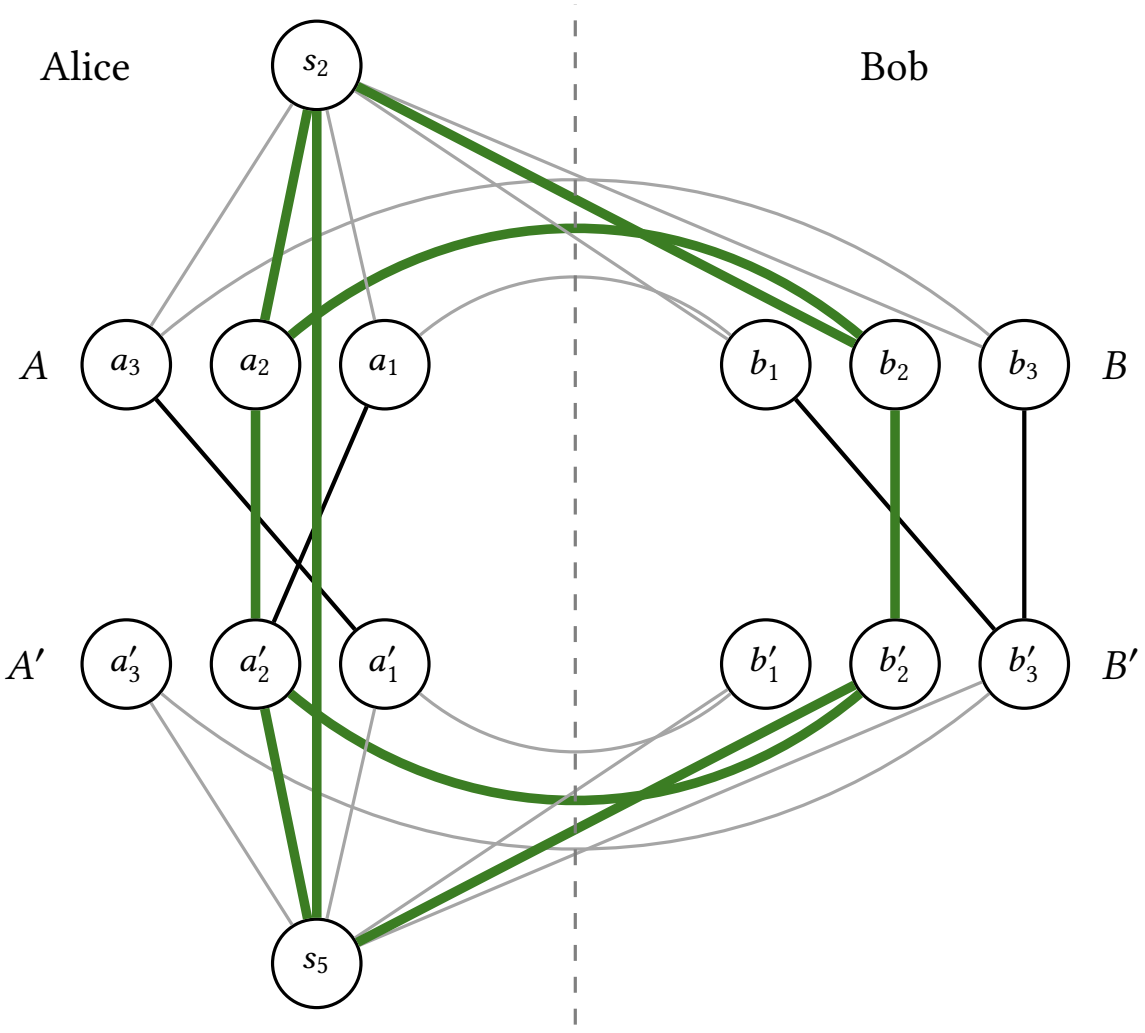
\begin{figure}[!htb]
\centering
\begin{tikzpicture}[scale=0.9, every node/.style={transform shape},
  gv/.style={hv, minimum size=6.5mm, font=\scriptsize}]
  \foreach \i in {1,2,3} {
    \node[gv] (a\i) at ({-0.45-0.95*\i},1.1) {$a_{\i}$};
    \node[gv] (b\i) at ({0.45+0.95*\i},1.1) {$b_{\i}$};
    \node[gv] (ap\i) at ({-0.45-0.95*\i},-1.1) {$a'_{\i}$};
    \node[gv] (bp\i) at ({0.45+0.95*\i},-1.1) {$b'_{\i}$};
  }
  \foreach \i in {1,3} {
    \draw[heg] (a\i) to[bend left=40] (b\i);
    \draw[heg] (ap\i) to[bend right=40] (bp\i);
  }
  \draw[hok] (a2) to[bend left=40] (b2);
  \draw[hok] (ap2) to[bend right=40] (bp2);
  \draw[he] (a1) -- (ap2);
  \draw[he] (a3) -- (ap1);
  \draw[hok] (a2) -- (ap2);
  \draw[he] (b1) -- (bp3);
  \draw[he] (b3) -- (bp3);
  \draw[hok] (b2) -- (bp2);
  \node[gv] (s2) at (-1.9,3.3) {$s_2$};
  \foreach \i in {1,3} {
    \draw[heg] (s2) -- (a\i);
    \draw[heg] (s2) -- (b\i);
  }
  \draw[hok] (s2) -- (a2);
  \draw[hok] (s2) -- (b2);
  \node[gv] (s5) at (-1.9,-3.3) {$s_5$};
  \foreach \i in {1,3} {
    \draw[heg] (s5) -- (ap\i);
    \draw[heg] (s5) -- (bp\i);
  }
  \draw[hok] (s5) -- (ap2);
  \draw[hok] (s5) -- (bp2);
  \draw[hok] (s2) -- (s5);
  \draw[cgray, dashed, line width=0.6pt] (0,-3.75) -- (0,3.75);
  \node[font=\small] at (-3.6,3.3) {Alice};
  \node[font=\small] at (2.35,3.3) {Bob};
  \node[font=\small, anchor=east] at (-3.75,1.1) {$A$};
  \node[font=\small, anchor=east] at (-3.75,-1.1) {$A'$};
  \node[font=\small, anchor=west] at (3.75,1.1) {$B$};
  \node[font=\small, anchor=west] at (3.75,-1.1) {$B'$};
\end{tikzpicture}
\caption{The lower-bound graph for $h=6$ and $m=3$; a copy of
$\overline{C_6}$ is highlighted in green.}
\Description{The four sets and the two fixed vertices are split between Alice and Bob, with one
six-vertex copy highlighted.}
\label{fig:qh-lower}
\end{figure}

\begin{proof}[Proof of Theorem~\ref{thm:qh-lower}]
For $h=5$, the bounds of~\cite{DKO14,LGM21} apply since $C_5=\overline{C_5}$. Let $h\ge6$, and let
Alice and Bob hold matrices $X,Y\in\{0,1\}^{m\times m}$. Define the sets
$A=\{a_i\}$, $A'=\{a'_j\}$, $B=\{b_i\}$ and $B'=\{b'_j\}$, which correspond to vertices
$0,3,4,1$ in a copy of $\overline{C_h}$, respectively. Add the edges $\{a_i,a'_j\}$
with $X_{ij}=1$, the edges $\{b_i,b'_j\}$ with $Y_{ij}=1$, and the two matchings of the edges
$\{a_i,b_i\}$ and $\{a'_j,b'_j\}$. Every vertex $q\notin\{0,1,3,4\}$ of $\overline{C_h}$ is represented by one vertex
$s_q$, connected to all vertices of a set from $A,A',B,B'$, and to the other fixed vertices,
exactly when the corresponding vertices are adjacent in $\overline{C_h}$
(see Figure~\ref{fig:qh-lower}).

If $X_{ij}=Y_{ij}=1$, then
\[
\{a_i,a'_j,b_i,b'_j\}\cup\{s_q:q\notin\{0,1,3,4\}\}
\]
induces $\overline{C_h}$. Conversely, suppose that a set $S$ induces $\overline{C_h}$. Since
$\overline{C_h}$ has no independent set
of size three, and both $A\cup B'$ and $A'\cup B$ are independent, $S$ contains at most four
vertices from $A\cup A'\cup B\cup B'$. It must therefore contain all $h-4$ vertices from
$\{s_q:q\notin\{0,1,3,4\}\}$. Every vertex of $\overline{C_h}$ has exactly two non-neighbors. Since $1$ and $3$ are the
neighbors of $2$ on $C_h$, the vertex $s_2$ is adjacent to every vertex of $S$ except those in $A'\cup B'$,
so $S$ has two vertices in $A'\cup B'$ and two in $A\cup B$. The two vertices in $A'\cup B'$ are adjacent,
as otherwise they would form an independent set of size three with $s_2$, and since $A'$ and $B'$ are
independent and the edges between them form a matching, they are $a'_j$ and $b'_j$ for some $j$. Since
$A\cup B'$ and $A'\cup B$ are independent, each contains at most two vertices of $S$, including $b'_j$ and
$a'_j$, respectively, so the two vertices in $A\cup B$ are some $a_i$ and $b_k$. Since $h\ge6$, the vertex
$s_{h-1}$ exists, and as $h-1$ and $0$ are neighbors on $C_h$, the two non-neighbors of $a_i$ are $b'_j$
and $s_{h-1}$. Hence $a_i$ is adjacent to $b_k$ and to $a'_j$, that is, $k=i$ and $X_{ij}=1$. Similarly,
the two non-neighbors of $b'_j$ are $a_i$ and $s_2$, so $b'_j$ is adjacent to $b_i$, that is, $Y_{ij}=1$.
Therefore, no induced $\overline{C_h}$ exists iff the inputs are disjoint.

By setting $V_A=A\cup A'\cup\{s_q:q\notin\{0,1,3,4\}\}$ and
$V_B=B\cup B'$, and $\mathcal P$ to be $\overline{C_h}$-freeness, all conditions of
Lemma~\ref{lem:simulation} are satisfied. The cut has $O(m)$ edges and the graph has
$n=4m+h-4$ vertices. Applying Lemma~\ref{lem:simulation} with
$\operatorname{CC}^R(f)=\Omega(m^2)$ from Lemma~\ref{lem:set-intersection} gives
$\Omega(n/\log n)$ rounds.
\end{proof}

\section{Learning factorial hereditary classes}\label{app:hereditary}

The algorithm of Section~\ref{sec:p4} learns every graph of a much larger family of classes, in $O(n)$
rounds. A class of graphs is \emph{hereditary} if it is closed under isomorphism and under taking
induced subgraphs, and \emph{factorial} if it contains at most $2^{O(n\log n)}$ graphs on $n$ labeled
vertices~\cite{SZ94}. An \emph{adjacency labeling scheme}~\cite{KNR92} with labels of $b$ bits assigns
to every vertex of every graph in the class a label of $b$ bits, such that a fixed decoder decides from
the labels of any two vertices whether they are adjacent.

\begin{proof}[Proof of Theorem~\ref{thm:hereditary}]
The algorithm is that of Section~\ref{sec:p4}, with three changes. First, the vertices build a
breadth-first search tree instead of a load-one tree, in $O(n)$ rounds, and all messages between the
vertices and the root take $O(n)$ rounds over this tree by pipelining. Second, matrices as in
Lemma~\ref{lem:sketch}, with $O(\log n)$ rows, exist for $\mathcal{G}$ in place of cographs, with the
same proof: it uses only that induced subgraphs of graphs in the class belong to the class, and that
the class has $2^{O(d\log d)}$ graphs on $d$ labeled vertices, so that there are $2^{O(d\log n)}$
events with $|D|=d$. Third, the root sends every vertex its label under the labeling scheme of
$\mathcal{G}$, and the vertices check their edges with its decoder. The degree check and the proof of
correctness are unchanged.
\end{proof}

Cographs, permutation graphs and interval graphs satisfy the conditions of
Theorem~\ref{thm:hereditary}. A graph is a \emph{permutation graph} if its vertices have two linear
orders such that two vertices are adjacent exactly when the two orders disagree on them. The
positions of a vertex in the two orders form its label, and there are at most $(n!)^2$ permutation
graphs on $n$ labeled vertices. An \emph{interval graph} is the intersection graph of intervals on a
line. After sorting the $2n$ endpoints, the label of $v$ is the pair of positions of the endpoints of
its interval, and two vertices are adjacent exactly when their intervals intersect; interval graphs
have at most $(2n)!$ such representations, so they form a factorial class. Once a vertex knows $G$,
every problem whose output has $O(\log n)$ bits per vertex can be solved in $O(n)$ additional rounds,
including problems such as minimum vertex cover that require $\tilde\Omega(n^2)$ rounds on general
graphs~\cite{CKP17}.

\section{SageMath verification of Table~\ref{tab:classification}}\label{app:sage}

The following SageMath script enumerates every subset of the chords of $C_k$, for
$k\in\{5,6,7\}$. It computes $s_{C_k}(F)$ by enumerating the Hamiltonian cycles of $F$, tests the
three conditions of Lemma~\ref{lem:counters} in the order used in Table~\ref{tab:classification},
and verifies both the counts in the table and the claimed exceptional graphs.

\begin{Verbatim}
from itertools import combinations, permutations


def cycle_edges(k):
    return {tuple(sorted((i, (i + 1) % k))) for i in range(k)}


def graph_with_chords(k, chosen_chords):
    edges = cycle_edges(k) | set(chosen_chords)
    return Graph([range(k), edges], format="vertices_and_edges")


def number_of_hamiltonian_cycles(F):
    """Count undirected Hamiltonian cycles, fixing vertex 0."""
    count = 0
    for order in permutations(range(1, F.num_verts())):
        walk = (0,) + order
        if all(F.has_edge(walk[i], walk[(i + 1) % len(walk)])
               for i in range(len(walk))):
            count += 1
    return count // 2  # The two orientations describe the same cycle.


def condition_A(F):
    for r in F:
        closed_neighborhood = {r} | set(F.neighbors(r))
        if all(u in closed_neighborhood or v in closed_neighborhood
               for u, v in F.edges(labels=False)):
            return True
    return False


def edges_are_covered(F, vertices, closed_neighborhood):
    return all(u in closed_neighborhood or v in closed_neighborhood
               for u, v in F.subgraph(vertices).edges(labels=False))


def condition_B(F):
    vertices = set(F)
    for a, b in F.edges(labels=False):
        for a, b in [(a, b), (b, a)]:
            for s in vertices - {a, b}:
                remaining = sorted(vertices - {a, b, s})
                for mask in range(1 << len(remaining)):
                    L = {remaining[i] for i in range(len(remaining))
                         if mask & (1 << i)}
                    R = set(remaining) - L
                    if any(F.has_edge(u, v) for u in L for v in R):
                        continue
                    closed_a = {a} | set(F.neighbors(a))
                    closed_b = {b} | set(F.neighbors(b))
                    if (edges_are_covered(F, {a, b, s} | L, closed_a)
                            and edges_are_covered(
                                F, {a, b, s} | R, closed_b)):
                        return True
    return False


def condition_C(F):
    for s in F:
        remainder = F.copy()
        remainder.delete_vertex(s)
        if remainder.is_forest():
            return True
    return False


prism = Graph([
    range(6),
    [(0, 1), (1, 2), (2, 0),
     (3, 4), (4, 5), (5, 3),
     (0, 3), (1, 4), (2, 5)]
], format="vertices_and_edges")
Q7 = graphs.CycleGraph(7).complement()


def classify(F, k):
    hamiltonian_cycles = number_of_hamiltonian_cycles(F)
    if k == 6 and F.is_isomorphic(prism):
        assert hamiltonian_cycles == 3
        return "zero modulo 3"
    if k == 7 and hamiltonian_cycles % 2 == 0:
        return "zero modulo 2"
    if condition_A(F):
        return "(A)"
    if condition_B(F):
        return "(B)"
    if condition_C(F):
        return "(C)"
    if k == 7:
        assert F.is_isomorphic(Q7)
        assert hamiltonian_cycles == 23
        return "Q7"
    raise AssertionError("An unclassified graph was found")


expected = {
    5: {"(A)": 31, "(B)": 1},
    6: {"zero modulo 3": 3, "(A)": 493, "(B)": 15, "(C)": 1},
    7: {"zero modulo 2": 11992, "(A)": 4011, "(B)": 350,
        "(C)": 8, "Q7": 23},
}

for k in [5, 6, 7]:
    cycle = cycle_edges(k)
    chords = [edge for edge in combinations(range(k), 2)
              if edge not in cycle]
    counts = {}
    for mask in range(1 << len(chords)):
        chosen = [tuple(chords[i]) for i in range(len(chords))
                  if mask & (1 << i)]
        row = classify(graph_with_chords(k, chosen), k)
        counts[row] = counts.get(row, 0) + 1
    assert counts == expected[k]
    assert sum(counts.values()) == 2 ** len(chords)
    print("k = {}: {}".format(k, counts))
\end{Verbatim}

\end{document}